\documentclass[12pt,journal,onecolumn,draftclsnofoot,letterpaper]{IEEEtran}

\usepackage{amsmath,amssymb,cite}
\usepackage{tikz}
\usepackage{graphicx}
\definecolor{ink}{RGB}{32,65,84}
\definecolor{wash}{RGB}{215,234,234}
\definecolor{rulegray}{RGB}{154,174,182}

\usepackage[hidelinks]{hyperref}

\newtheorem{theorem}{Theorem}

\newtheorem{corollary}[theorem]{Corollary}
\newtheorem{lemma}[theorem]{Lemma}

\newtheorem{remark}[theorem]{Remark}
\newtheorem{example}[theorem]{Example}

\newcommand{\OA}{\operatorname{OA}}
\title{Zero-Error Relay Coding and Erasure Recovery: The Anti-Latin Hypercube Method}
\author{Xiaodong Niu, Zijun Hao, Xi Ge and Zihong Tian%
\thanks{This work was supported by the Science Research Project of Hebei Education Department (Grant No. JCZX2026032), and the Natural Science Foundation of Hebei Province (Grant No. A2025205023). The authors are with the School of Mathematical Sciences, Hebei Normal University, Shijiazhuang 050024, China. Corresponding author: Zihong Tian (tianzh68@163.com). E-mail for Xiaodong Niu: nxd0721@163.com, Zijun Hao: 19324993743@163.com, Xi Ge: 2926822170@qq.com.}}
\begin{document}
\maketitle
\begin{abstract}
The optimality of linear network codes against eavesdropping and tampering depends on the adversary's access to network links. For single-hop relay networks with a single transmission, Hayashi and Cai demonstrated that nonlinear coding based on decodable anti-Latin squares achieves imperfect security unattainable by linear codes, even under sequential error injection. Motivated by their work, we generalize the two-dimensional differential decoding model to \(t\) inputs, requiring each scalar output to exhibit repetitions along every coordinate line while jointly enabling zero-error recovery of the \(t-1\) differentials relative to the first input. Over finite fields, we show that global balance and coordinate-line repetition preclude affine scalar-output functions. For any alphabet size \(d\geq 3\), we establish that exactly two outputs are necessary and sufficient for \(t=2\), whereas for \(t\geq 3\), exactly \(t-1\) globally balanced outputs suffice, attaining the counting lower bound. Our constructions employ permutations of two- or three-coordinate blocks, with both encoding and decoding requiring \(O(t)\) modular arithmetic operations and conditional tests. Furthermore, under the requirement that any \(t\) unerased outputs uniquely determine the full input, we establish a connection with orthogonal arrays. For \(t=3\) and every \(d\geq 3\), the maximum number of outputs satisfying the coordinate-line repetition constraint equals the maximum number of columns of an orthogonal array of strength three and index one. For each fixed \(t>3\), we derive explicit order thresholds guaranteeing attainment of the corresponding unconstrained maximum.
\end{abstract}

\section{Introduction}
A fundamental problem in secure network coding is to design encoding functions that restrict the information available from individual channels while ensuring reliable decoding from their joint outputs. In the two-input relay model studied by Hayashi and Cai \cite{hayashi}, these requirements lead to decodable anti-Latin squares. This connection motivates a natural question: how can the underlying coding framework and its associated combinatorial structures be extended to an arbitrary number of input channels? To address this question, we first revisit the two-dimensional model and then formulate its high-dimensional counterpart, which leads to the study of orthogonal anti-Latin hypercubes and their applications to differential decoding and full input recovery.

\subsection{From Secure Network Coding to Orthogonal Anti-Latin Squares}
Secure information transmission over networks is an important research topic in information theory and coding theory. Since some channels in a network may be wiretapped or tampered with by malicious adversaries, the design of network coding schemes that simultaneously achieve confidentiality and reliability has attracted considerable attention. Cai and Yeung \cite{CaiYeung2002,CaiYeung2011} introduced the wiretap network model, laying the theoretical foundation for the study of secure network coding. Since then, researchers have investigated a wide range of network topologies and adversarial models. Although linear network coding is optimal under certain network models, such optimality generally relies on specific network structures and restrictions on the adversary's capabilities. When the network topology or adversarial model changes, nonlinear network coding may offer security advantages that linear network coding cannot achieve.

Hayashi and Cai \cite{hayashi} investigated secure nonlinear network coding for single-hop relay {\mbox networks.} In this model, the sender Alice transmits information to a relay node over two channels; the relay applies a deterministic encoding operation to the received data and forwards the encoded information to the legitimate receiver Bob via another two channels. It is assumed that the malicious adversary Eve can wiretap one channel at the relay input and one channel at the relay output. By tampering with the intercepted input, Eve may influence the relay's encoding process in an attempt to gain additional information about the original message. Hayashi and Cai proved that, under this network model, linear network coding fails to achieve imperfect security, whereas a suitably designed nonlinear code can attain this security objective.

To characterize nonlinear encoding functions satisfying the above security requirements, Hayashi and Cai \cite{hayashi} introduced the notion of an anti-Latin square. Let the original message to be transmitted by Alice be \(m\in\mathbb Z_d\), the additive group of integers modulo \(d\), and let \(l\) be a random variable independent of \(m\) and uniformly distributed over \(\mathbb Z_d\). Alice sends \((l,m+l)\) to the relay node, which applies two deterministic encoding functions to map the received information into two output symbols. Each encoding function can be represented by a \(d\times d\) square matrix. If Eve wiretaps the first input channel, replaces the symbol on that channel with \(r\in\mathbb Z_d\), and wiretaps one output channel, then the row indexed by \(r\) in the corresponding encoding matrix must contain pairwise distinct entries for Eve to recover the second input symbol \(m+l\) from the observed output for every possible input. Together with the previously wiretapped value \(l\), Eve can then reconstruct the original message \(m\). Analogous conditions on the columns of the encoding matrix arise when Eve attacks the second input channel. Therefore, to prevent error-free recovery of the original message for all possible inputs under this adversarial model, every row and every column of each encoding matrix must contain at least one repeated entry. A square matrix satisfying this property is called an anti-Latin square.

On the other hand, while ensuring information security, it is also necessary to guarantee that Bob can correctly recover the original message when the information remains untampered. For convenience of exposition, we order the two relay inputs such that the random variable comes first and the sum of the original message and the random variable comes second. Thus, for any given message \(m\in\mathbb Z_d\), the set of all possible input symbol pairs at the relay is
\[
D_m=\{(x,x+m):x\in\mathbb Z_d\}.
\]
Let \(A=(a(x,y))\) and \(B=(b(x,y))\) denote the two encoding matrices of the relay, where \(x,y\in\mathbb Z_d\). When the relay receives the input pair \((x,y)\), it produces the output pair \((a(x,y),b(x,y))\). Accordingly, the set of all possible output symbol pairs associated with message \(m\) is
\[
S_m=
\{(a(x,x+m),b(x,x+m)):x\in\mathbb Z_d\}.
\]
To ensure that Bob can uniquely determine the original message from the two received output symbols, the sets of output pairs corresponding to distinct messages must be pairwise disjoint. That is, for any distinct \(m,m'\in\mathbb Z_d\),
$
S_m\cap S_{m'}=\varnothing.
$
A pair of anti-Latin squares satisfying this condition is called a decodable pair of anti-Latin squares. Hayashi and Cai \cite{hayashi} proved that a decodable pair of anti-Latin squares of order \(d\) exists for every integer \(d\ge 3\), thereby establishing a connection between anti-Latin squares and secure nonlinear network coding.

Building on the work of Hayashi and Cai, Aoyama et al. \cite{aoyama} further imposed a balance condition on anti-Latin squares: each symbol occurs exactly \(d\) times in the entire square, and they investigated the existence and maximum number of mutually orthogonal anti-Latin squares. Whereas decodability only requires that outputs corresponding to distinct original messages are distinguishable, orthogonality demands that, when two anti-Latin squares are superimposed, every ordered pair of symbols appears exactly once. Consequently, the joint output of two orthogonal anti-Latin squares uniquely determines not only the original message but also the full input to the relay.

A classical Latin square requires each symbol to appear exactly once in every row and every column, while an anti-Latin square requires every row and every column to contain a repeated entry. Despite their different local structural properties, they share the same definition of orthogonality: upon superimposition, every ordered symbol pair occurs exactly once. Let \(N_L(d)\) and \(N_A(d)\) denote the maximum numbers of mutually orthogonal Latin squares and mutually orthogonal balanced anti-Latin squares of order \(d\), respectively. Using the connection between mutually orthogonal anti-Latin squares and orthogonal arrays, together with deterministic rearrangements, probabilistic arguments, and analysis of small orders, Aoyama et al. \cite{aoyama} proved that
\[
N_A(d)=
\begin{cases}
N_L(d)+1, & d=3,\\
N_L(d)+2, & d\geq 4.
\end{cases}
\]
This result reveals an intrinsic relationship between mutually orthogonal anti-Latin squares and mutually orthogonal Latin squares.

\subsection{From High-Dimensional Secure Network Coding to Orthogonal Anti-Latin Hypercubes}\label{sec:model}
In the single-hop relay network described above, the relay receives information over two input channels, and each encoding function is represented by a square matrix. When one input variable is fixed, the values of the encoding function along the corresponding row or column determine whether the other input variable can be uniquely recovered from a single output symbol. Naturally, as the number of relay input channels increases from two to more, the encoding functions generalize from square matrices to higher-dimensional arrays, and fixing a subset of input variables corresponds to taking a section or coordinate line of the high-dimensional array. Moreover, a larger number of input channels offers new ways to represent the original message and jointly transmit multiple message symbols. We first consider a single-hop relay network with three input channels, then extend the setup to an arbitrary number of input channels. On this basis, we characterize the decodability, single-output message ambiguity, and balance of the encoding functions.

\paragraph{Generalization from two to three input channels}
In the single-hop relay network with two input channels described above, the sender Alice encodes the original message \(m\in\mathbb Z_d\) using a random variable \(a\in\mathbb Z_d\) and transmits
\[
\mathbf{x}=(x_1,x_2)=(a,a+m)
\]
to the relay node. The legitimate receiver Bob aims to recover the original message \(m=x_2-x_1\) from the relay's outputs.

When the number of relay input channels increases from two to three, two natural generalizations arise, depending on how message symbols and randomization variables are arranged.

The first generalization keeps the number of message symbols fixed while increasing the number of random variables. Let \(m\in\mathbb Z_d\) be the original message, and let \((a_1,a_2)\) be uniformly distributed over \(\mathbb Z_d^2\) and independent of \(m\). Alice sends
\[
\mathbf{x}=(x_1,x_2,x_3)
=(a_1,a_2,a_1+a_2+m)
\]
to the relay, so the original message can be written as
\[
m=x_3-x_1-x_2.
\]
Thus, for a fixed message \(m\in\mathbb Z_d\), the set of all admissible input vectors is
\[
D_m=
\{(x_1,x_2,x_3)\in\mathbb Z_d^3:x_3-x_1-x_2=m\}.
\]
Equivalently,
\[
D_m=
\{(a_1,a_2,a_1+a_2+m):a_1,a_2\in\mathbb Z_d\}.
\]
Clearly, \(|D_m|=d^2\).

The second generalization keeps the number of randomization variables fixed while increasing the number of message symbols. Specifically, we still use a single random variable \(a\), uniformly distributed over \(\mathbb Z_d\), as a common randomizer, together with two message symbols \(m_2,m_3\in\mathbb Z_d\), where \(a\) is independent of the message vector \((m_2,m_3)\). Alice transmits
\[
\mathbf{x}=(x_1,x_2,x_3)
=(a,a+m_2,a+m_3).
\]
The message vector to be recovered by Bob is then
\[
(m_2,m_3)=(x_2-x_1,x_3-x_1).
\]
Hence, for a fixed message vector \((m_2,m_3)\in\mathbb Z_d^2\), the set of all admissible input vectors is
\[
D_{(m_2,m_3)}
=
\{(a,a+m_2,a+m_3):a\in\mathbb Z_d\}.
\]
Clearly, \(|D_{(m_2,m_3)}|=d\). As the random variable \(a\) varies, all three coordinates of the input vector undergo the same translation, while the associated message vector remains unchanged. In terms of the structure of the encoding array, the cyclic diagonals corresponding to a fixed message in the square matrix naturally generalize to cyclic diagonals of the three-dimensional array along the direction \((1,1,1)\).

These two generalizations realize information encoding for single-hop relay networks with three input channels by increasing either the number of randomization variables or the number of message symbols. The former introduces additional randomness while transmitting one message symbol, whereas the latter enables joint transmission of multiple message symbols using only one random variable. Since this paper focuses primarily on the decodability of differential messages and the minimal number of output channels required to satisfy the coordinate-line repetition condition, we adopt the second generalization and proceed to consider single-hop relay networks with arbitrarily many input channels.

\paragraph{Network coding model and message classes under multiple input channels}
For any positive integer \(r\), write \([r]=\{1,\ldots,r\}\). We consider a single-hop relay network with \(t\) input channels and \(s\) output channels, where \(t\ge 2\) and \(s\ge 1\). Let
\[
\mathbb Z_d^t=
\{(x_1,\ldots,x_t):x_i\in\mathbb Z_d,\ 1\le i\le t\},
\]
the direct product group of \(t\) copies of \(\mathbb Z_d\), with addition and subtraction performed coordinatewise.

The sender Alice wishes to transmit a message vector
\[
\mathbf{m}=(m_2,\ldots,m_t)\in\mathbb Z_d^{t-1}
\]
to the legitimate receiver Bob. To this end, Alice introduces a random variable \(a\), uniformly distributed over \(\mathbb Z_d\) and independent of the message, and sends the input vector
\[
\mathbf{x}=(x_1,x_2,\ldots,x_t)
=(a,a+m_2,\ldots,a+m_t)
\]
to the relay over the \(t\) input channels, where \(x_i\) denotes the symbol carried on the \(i\)-th input channel for \(i\in[t]\). Under this encoding rule, the message vector can be recovered as
\[
\mathbf{m}=(x_2-x_1,\ldots,x_t-x_1).
\]
For later convenience, define the message function
\[
\begin{aligned}
\mu:\mathbb Z_d^t&\longrightarrow\mathbb Z_d^{t-1},\\
\mathbf{x}&\longmapsto
(x_2-x_1,\ldots,x_t-x_1).
\end{aligned}
\]
This map sends each input vector to its associated message vector, so that \(\mu(\mathbf{x})=\mathbf{m}\).

Two input vectors \(\mathbf{x}=(x_1,\ldots,x_t)\) and \(\mathbf{x}'=(x'_1,\ldots,x'_t)\) correspond to the same message if and only if
$
x_i-x_1=x'_i-x'_1,~ 2\le i\le t.
$
Equivalently, there exists some \(c\in\mathbb Z_d\) such that
$
x'_i=x_i+c,~ i\in [t].
$
That is, adding the same constant to all coordinates of an input vector leaves its message unchanged.

Therefore, for a fixed message vector \(\mathbf{m}=(m_2,\ldots,m_t)\in\mathbb Z_d^{t-1}\), let
\[
\begin{aligned}
D_{\mathbf{m}}
&=\mu^{-1}(\mathbf{m})\\
&=\{\mathbf{x}\in\mathbb Z_d^t:
\mu(\mathbf{x})=\mathbf{m}\}\\
&=\{(a,a+m_2,\ldots,a+m_t):a\in\mathbb Z_d\},
\end{aligned}
\]
and call this set the message class of \(\mathbf{m}\). Since each input vector determines a unique message vector and \(a\) runs over all elements of \(\mathbb Z_d\), the input space \(\mathbb Z_d^t\) is partitioned into \(d^{t-1}\) pairwise disjoint message classes, each containing exactly \(d\) input vectors.

Upon receiving the input vector \(\mathbf{x}=(x_1,\ldots,x_t)\), the relay transmits encoded symbols to Bob over the \(s\) output channels. For each \(j\in[s]\), define a deterministic encoding function
\[
f_j:\mathbb Z_d^t\longrightarrow\mathbb Z_d,
\]
where \(f_j\) specifies the encoding rule for the \(j\)-th output channel: given the \(t\) input symbols \(x_1,\ldots,x_t\), it produces the output symbol
\[
y_j=f_j(x_1,\ldots,x_t).
\]
The output vector sent by the relay to Bob is thus
\[
\mathbf{y}=(y_1,\ldots,y_s)
=(f_1(\mathbf{x}),\ldots,f_s(\mathbf{x})).
\]
The joint encoding map of the relay is
\[
\begin{aligned}
F:\mathbb Z_d^t&\longrightarrow\mathbb Z_d^s,\\
\mathbf{x}&\longmapsto
(f_1(\mathbf{x}),\ldots,f_s(\mathbf{x})),
\end{aligned}
\]
so that \(F(\mathbf{x})=\mathbf{y}\).

From the perspective of combinatorial design, each encoding function \(f_j\) may be represented as a \(t\)-dimensional array of order \(d\) with symbol set \(\mathbb Z_d\), whose entry at position \((x_1,\ldots,x_t)\) is \(f_j(x_1,\ldots,x_t)\). The \(s\) encoding functions used by the relay therefore correspond to \(s\) such \(t\)-dimensional arrays of order \(d\). In particular, when \(t=s=2\), the two encoding functions reduce precisely to the two encoding matrices considered by Hayashi and Cai \cite{hayashi}.

In the network coding model described above, the legitimate receiver Bob aims to uniquely determine the original message vector \(\mu(\mathbf{x})\) from the received output vector \(\mathbf{y}=F(\mathbf{x})\) when the transmission is untampered, without recovering the full input vector \(\mathbf{x}\).

On the other hand, the malicious adversary Eve may wiretap or alter information on a subset of the input channels and use the resulting output information to infer the original message. Therefore, the central motivation for investigating the combinatorial properties required of the encoding functions is to guarantee correct decoding for the legitimate receiver while ensuring that, under the specified observation model, the adversary cannot distinguish all possible messages from the available observations.

\paragraph{Adversary observations and the local repetition condition}
In the single-hop relay network with two input channels described above, fixing one input variable while varying the remaining one corresponds to a row or column of the encoding matrix. As the number of input channels increases, fixing a subset of input variables yields the corresponding section of the encoding array. In particular, for a single-hop relay network with \(t\) input channels, fixing one input variable produces a \((t-1)\)-dimensional section, whereas fixing \(t-1\) input variables yields a coordinate line.

We first consider the scenario in which Eve actively attacks one input channel and wiretaps one output channel. Let the intended input vector at the relay be \(\mathbf{x}=(x_1,\ldots,x_t)\). Suppose Eve wiretaps the original symbol \(x_i\) on the \(i\)-th input channel and replaces it with \(r\in\mathbb Z_d\). The relay then receives the modified input vector
\[
\widetilde{\mathbf{x}}
=
(x_1,\ldots,x_{i-1},r,x_{i+1},\ldots,x_t).
\]
Clearly, \(\widetilde{\mathbf{x}}\) belongs to the set
\[
\Omega_{i,r}
=
\{(x_1,\ldots,x_t)\in\mathbb Z_d^t:x_i=r\},
\]
which is the section of the encoding array obtained by fixing the \(i\)-th coordinate to \(r\).

If Eve further wiretaps the \(j\)-th output channel, she obtains the output symbol
\[
y_j=f_j(\widetilde{\mathbf{x}}).
\]
Under this attack, Eve's available information consists of the original input symbol \(x_i\), the tampered value \(r\), and the output symbol \(y_j\). The value of \(y_j\) is determined by the restriction of \(f_j\) to the section \(\Omega_{i,r}\). If there exist two distinct input vectors \(\mathbf{u},\mathbf{v}\in\Omega_{i,r}\) such that
$
f_j(\mathbf{u})=f_j(\mathbf{v}),
$
then the same output symbol may correspond to two distinct tampered input vectors for Eve. Since the \(i\)-th coordinates of both \(\mathbf{u}\) and \(\mathbf{v}\) equal \(r\), the definition of the message function \(\mu\) implies
$
\mu(\mathbf{u})\neq\mu(\mathbf{v}).
$

Now restore the \(i\)-th coordinate of \(\mathbf{u}\) and \(\mathbf{v}\) to the original value \(x_i\) intercepted by Eve, and denote the resulting vectors by \(\mathbf{u}'\) and \(\mathbf{v}'\), respectively. Since \(\mathbf{u}'\) and \(\mathbf{v}'\) are distinct and share the same \(i\)-th coordinate, we have
$
\mu(\mathbf{u}')\neq\mu(\mathbf{v}').
$ This shows that even when Eve knows the wiretapped original input symbol and the value she injected, the same output symbol may still correspond to different original messages, so Eve cannot always uniquely recover the message. Every such section contains a coordinate line in a direction other than the fixed coordinate. The coordinate-line repetition condition imposed below therefore guarantees a collision in the section. This conclusion concerns ambiguity of the observations in a single transmission, and its probabilistic interpretation requires an appropriate prior distribution. Correct decoding at Bob is considered for untampered inputs.

We next consider the case where Eve may wiretap more input channels. Suppose Eve wiretaps all \(t-1\) input channels except the \(i\)-th one, also wiretaps the \(j\)-th output channel, and performs no tampering. In this setting, Eve only lacks the symbol on the \(i\)-th input channel. Let the vector of known input symbols be
\[
\mathbf{x}_{-i}
=
(x_1,\ldots,x_{i-1},x_{i+1},\ldots,x_t)
\in\mathbb Z_d^{t-1},
\]
and define the set of all possible input vectors consistent with these known symbols as
\[
\ell_i(\mathbf{x}_{-i})
=
\{(x_1,\ldots,x_{i-1},z,x_{i+1},\ldots,x_t):
z\in\mathbb Z_d\}.
\]
This set is called a coordinate line of the encoding array along the \(i\)-th coordinate direction: only the \(i\)-th coordinate varies, while all other coordinates remain fixed. Under this wiretapping setup, Eve must determine the unknown input symbol from the known input information together with the output symbol \(y_j\), and thereby recover the original message.

It follows from the definition of \(\mu\) that the restriction of \(\mu\) to any coordinate line is injective. Indeed, if two vectors \(\mathbf{u}=(u_1,\dots,u_t)\) and \(\mathbf{v}=(v_1,\dots,v_t)\) on the same coordinate line satisfy \(\mu(\mathbf{u})=\mu(\mathbf{v})\), then there exists some \(c\in\mathbb Z_d\) such that \(v_h=u_h+c\) for all \(1\le h\le t\). Since \(\mathbf{u}\) and \(\mathbf{v}\) agree on all coordinates except the \(i\)-th one and \(t\ge 2\), we must have \(c=0\), so \(\mathbf{u}=\mathbf{v}\). Consequently, distinct input vectors on the same coordinate line always correspond to distinct original messages.

If there exist two distinct input vectors \(\mathbf{u},\mathbf{v}\in\ell_i(\mathbf{x}_{-i})\) such that
$
f_j(\mathbf{u})=f_j(\mathbf{v}),
$ 
then \(\mu(\mathbf{u})\neq\mu(\mathbf{v})\). This means Eve cannot distinguish the two input vectors from this output symbol, and hence cannot uniquely determine the associated original message.

Based on this analysis, to ensure local message ambiguity for the encoding function along every coordinate line, we require that the restriction of each encoding function \(f_j\) to any coordinate line is non-injective, i.e.,
\[
\left|f_j\bigl(\ell_i(\mathbf{x}_{-i})\bigr)\right|<d,
\]
for all \(i\in[t]\), \(j\in[s]\), and \(\mathbf{x}_{-i}\in\mathbb Z_d^{t-1}\). Equivalently, every coordinate line of each encoding array contains at least one repeated entry.

In particular, when \(t=2\), the coordinate lines of the encoding array are exactly the rows and columns of the encoding matrix, and the above condition recovers the row and column repetition condition for anti-Latin squares. This provides a natural justification for extending anti-Latin squares to higher-dimensional arrays.

\paragraph{Decodability, coordinate-line repetition, and global balance}
Based on the foregoing network coding model and the adversary's observation model, we now impose conditions on the relay encoding functions from three perspectives: the legitimate receiver's ability to recover information, the adversary's ability to distinguish messages, and the global symbol distribution of the encoding array.

\begin{enumerate}
	\item \textbf{Decodability.}
	When the input is untampered, the legitimate receiver Bob should be able to uniquely recover the original message vector from the relay's output vector. For any message vector \(\mathbf{m}\in\mathbb Z_d^{t-1}\), write
	\[
	F(D_{\mathbf{m}})
	=\{F(\mathbf{x}):\mathbf{x}\in D_{\mathbf{m}}\},
	\]
	the set of all possible output vectors associated with \(\mathbf{m}\). To guarantee unique recovery of the message, the output sets corresponding to distinct message vectors must be pairwise disjoint: for any distinct \(\mathbf{m},\mathbf{m}'\in\mathbb Z_d^{t-1}\),
	$
	F(D_{\mathbf{m}})\cap F(D_{\mathbf{m}'})
	=\varnothing.
	$
	Equivalently, for all \(\mathbf{x},\mathbf{x}'\in\mathbb Z_d^t\),
	\[
	F(\mathbf{x})=F(\mathbf{x}')
	\Longrightarrow
	\mu(\mathbf{x})=\mu(\mathbf{x}').
	\]
	Hence there exists a decoding map
	\[
	D:\mathbb Z_d^s\longrightarrow\mathbb Z_d^{t-1},
	\]
	such that for every \(\mathbf{x}\in\mathbb Z_d^t\),
	\[
	D(F(\mathbf{x}))=\mu(\mathbf{x}).
	\]
	That is, Bob can convert the received output vector into the original message vector via \(D\), without reconstructing the full input vector.

	\item \textbf{Coordinate-line repetition.}
	To prevent Eve from always uniquely determining the message vector when she knows \(t-1\) input symbols and wiretaps a single output channel, we require that the restriction of each encoding function \(f_j\) to every coordinate line is non-injective. Specifically, for all \(1\le i\le t\), \(1\le j\le s\), and \(\mathbf{x}_{-i}\in\mathbb Z_d^{t-1}\), there exist two distinct input vectors \(\mathbf{u},\mathbf{v}\in\ell_i(\mathbf{x}_{-i})\) such that 
$	f_j(\mathbf{u})=f_j(\mathbf{v}).$ 
	Since the restriction of \(\mu\) to any coordinate line is injective, it follows that
	$
	\mu(\mathbf{u})\neq\mu(\mathbf{v}).
	$
	Thus the same output symbol may correspond to different message vectors. This condition is equivalent to
	$
	\left|f_j\bigl(\ell_i(\mathbf{x}_{-i})\bigr)\right|<d,
	$ 
	i.e., every coordinate line of each encoding array contains at least one repeated entry. In particular, when \(t=2\), this condition reduces exactly to the row and column repetition condition for anti-Latin squares.

	\item \textbf{Global balance.}
	To ensure a uniform overall distribution of symbols in the encoding array, each encoding function \(f_j\) must take every symbol equally often over the entire input space \(\mathbb Z_d^t\). The input space contains \(d^t\) vectors, and the output alphabet \(\mathbb Z_d\) has \(d\) symbols, so the condition reads
	\[
	\bigl|\{\mathbf{x}\in\mathbb Z_d^t:
	f_j(\mathbf{x})=b\}\bigr|=d^{t-1},
	\]
	for all \(b\in\mathbb Z_d\) and \(1\le j\le s\). Equivalently, each symbol of \(\mathbb Z_d\) appears exactly \(d^{t-1}\) times in each encoding array. If the input vector is uniformly distributed over \(\mathbb Z_d^t\), this condition is equivalent to the output symbol on each output channel being uniformly distributed over \(\mathbb Z_d\).
\end{enumerate}

The three conditions above characterize the relay encoding functions from different perspectives. Decodability constrains the joint evaluations of multiple encoding functions, coordinate-line repetition constrains the local behavior of a single encoding function, and global balance constrains the global symbol distribution of a single encoding function. Together, these conditions justify the extension of anti-Latin squares and their orthogonality to higher dimensions.

Given an encoding function
\[
f:\mathbb Z_d^t\longrightarrow\mathbb Z_d,
\]
let its associated \(t\)-dimensional array of order \(d\) be
\[
A_f=(f(x_1,\ldots,x_t))_{(x_1,\ldots,x_t)\in\mathbb Z_d^t}.
\]
If every coordinate line of \(A_f\) contains at least one repeated entry, i.e., the restriction of \(f\) to every coordinate line is non-injective, then \(A_f\) is called a \(t\)-dimensional line-type anti-Latin hypercube of order \(d\). If it additionally satisfies the global balance condition
\[
|\{\mathbf{x}\in\mathbb Z_d^t:f(\mathbf{x})=b\}|
=d^{t-1},\qquad b\in\mathbb Z_d,
\]
then it is called a balanced anti-Latin hypercube.

Let \(q=p^m\), where \(p\) is prime and \(m\ge 1\), and let \(\mathbb F_q\) denote the finite field with \(q\) elements. When the alphabet is \(\mathbb F_q\), global balance together with coordinate-line repetition rules out all affine scalar-output functions over \(\mathbb F_q\). Indeed, suppose \(f(\mathbf x)=c+\sum_{i=1}^t a_i x_i\) with some \(a_i\neq 0\). Then \(f\) is bijective on every coordinate line in the \(i\)-th direction. The coordinate-line repetition condition therefore forces all \(a_i\) to be zero, which makes \(f\) constant and contradicts global balance. This conclusion does not preclude constructing vector-linear maps over \(\mathbb F_p\) after regarding the alphabet as \(\mathbb F_p^m\).

Since there is a one-to-one correspondence between encoding functions and their encoding arrays, we abuse notation and use the encoding function \(f\) to refer also to its associated anti-Latin hypercube in the sequel.

\paragraph{Higher-order orthogonality and information recovery}
Beyond coordinate-line repetition and global balance for a single array, the joint symbol distribution of several arrays is also of interest. Let \(k\ge t\), and let
\[
f_1,f_2,\ldots,f_k:\mathbb Z_d^t\longrightarrow\mathbb Z_d
\]
be the encoding functions corresponding to \(k\) line-type anti-Latin hypercubes of order \(d\) and dimension \(t\). If for every choice of \(t\) distinct indices \(1\le j_1<j_2<\cdots<j_t\le k\), the joint encoding map
\[
\begin{aligned}
F_{j_1,\ldots,j_t}:\mathbb Z_d^t&\longrightarrow\mathbb Z_d^t,\\
\mathbf{x}&\longmapsto
(f_{j_1}(\mathbf{x}),\ldots,f_{j_t}(\mathbf{x}))
\end{aligned}
\]
is bijective, i.e., every ordered \(t\)-tuple in \(\mathbb Z_d^t\) occurs exactly once at the corresponding positions of the selected \(t\) arrays as \(\mathbf{x}\) runs over all input vectors, then the \(k\) anti-Latin hypercubes are said to be mutually \(t\)-orthogonal.

For any \(j\in [k]\) and \(b\in\mathbb Z_d\), select any \(t\) encoding functions including \(f_j\). By the definition of mutual \(t\)-orthogonality, when \(f_j\) is fixed to the value \(b\), the joint values of the remaining \(t-1\) selected functions run over all ordered tuples in \(\mathbb Z_d^{t-1}\), each exactly once. Consequently,
\[
|\{\mathbf{x}\in\mathbb Z_d^t:f_j(\mathbf{x})=b\}|
=d^{t-1}.
\]
This shows that mutual \(t\)-orthogonality implies global balance for each anti-Latin hypercube.

On the other hand, consider a single-hop relay network with \(t\) input channels and \(k\) output channels, where the \(k\) encoding functions correspond to a family of mutually \(t\)-orthogonal anti-Latin hypercubes. In the absence of tampering, Bob need only receive the values on any \(t\) output channels correctly; the bijectivity of the corresponding joint encoding map determines the full input vector \(\mathbf{x}\) uniquely, and hence the original message vector \(\mu(\mathbf{x})\). Therefore, if some output channels fail and their symbols cannot be received, Bob can still recover the full input vector and its associated message as long as at least \(t\) output channels operate correctly. In other words, this coding scheme tolerates the failure of up to \(k-t\) output channels, assuming the positions of the failed channels are known.

Thus higher-order orthogonality not only describes the joint symbol distribution of multiple anti-Latin hypercubes, but also improves the ability of the network coding scheme to recover information under partial output-channel failures. This provides a network-coding motivation for further investigating the maximum size, parameter bounds, and constructions of mutually \(t\)-orthogonal anti-Latin hypercubes.

\paragraph{Number of output channels for joint encoding}
For a shared-randomness single-hop relay network with \(t\) input channels and \(s\) output channels, a collection of encoding functions
\[
f_1,\ldots,f_s:\mathbb Z_d^t\longrightarrow\mathbb Z_d
\]
satisfying decodability and coordinate-line repetition is called a decodable differential coding scheme.

Since the message vector lies in \(\mathbb Z_d^{t-1}\), there are \(d^{t-1}\) distinct message classes. The relay output vector, by contrast, takes values in \(\mathbb Z_d^s\), so there are at most \(d^s\) distinct output vectors. Decodability requires that the output sets corresponding to distinct message classes are pairwise disjoint and nonempty, so
\[
d^{t-1}
\le
\sum_{\mathbf{m}\in\mathbb Z_d^{t-1}}|F(D_{\mathbf{m}})|
=|F(\mathbb Z_d^t)|
\le d^s,
\]
which yields
\[
s\ge t-1.
\]
A decodable differential coding scheme achieving this bound with \(t-1\) encoding functions is called meeting the counting bound.

We now compare the number of output channels required by separate encoding and by joint encoding. For \(d\ge 3\), by the existence theorem of Hayashi and Cai~\cite{hayashi}, one may encode each pair \((a,a+m_i)\) separately using a decodable pair of anti-Latin squares for each \(i\in\{2,\ldots,t\}\). Each differential message \(m_i\) consumes two output symbols, so the number of output channels under separate encoding is
\[
s_{\mathrm{ind}}=2(t-1).
\]
In contrast, if an optimal differential coding scheme exists for given \(d\) and \(t\), all differential messages can be recovered using only \(t-1\) output symbols, so the number of output channels under joint encoding is
\[
s_{\mathrm{joint}}=t-1.
\]
The number of saved output channels compared with the separate encoding scheme is therefore
\[
s_{\mathrm{ind}}-s_{\mathrm{joint}}=t-1,
\]
and the corresponding reduction ratio is
\[
\frac{s_{\mathrm{ind}}-s_{\mathrm{joint}}}
{s_{\mathrm{ind}}}
=\frac12.
\]

In particular, for a single-hop relay network with four input channels, encoding the three differential messages separately with decodable anti-Latin square pairs would require six output channels. If the corresponding optimal differential coding scheme exists, only three output channels suffice to recover all differential messages. This demonstrates that an optimal differential coding scheme can satisfy the coordinate-line repetition condition while reducing the number of required relay output channels. Section II determines when the counting bound is attained and gives explicit constructions.

\begin{figure}[!htbp]
	\centering
	\resizebox{\linewidth}{!}{%
		\begin{tikzpicture}[
    x=1cm,
    y=1cm,
    font=\small,
    nodebox/.style={
        draw=blue!55!black,
        fill=blue!6,
        rounded corners=2pt,
        minimum width=1.35cm,
        align=center
    },
    channel/.style={
        ->,
        >=stealth,
        thick,
        draw=blue!55!black
    },
    heading/.style={
        font=\bfseries,
        text=blue!50!black,
        align=center
    },
    description/.style={
        font=\footnotesize,
        align=center,
        text width=7.1cm
    },
    propertytitle/.style={
        font=\small\bfseries,
        text=blue!50!black,
        align=center,
        text width=4.8cm
    },
    propertytext/.style={
        font=\footnotesize,
        align=center,
        text width=4.65cm
    }
		]

		\begin{scope}

		\draw[
			rulegray,
			rounded corners=3pt
		]
		(0,0) rectangle (7.7,4.8);

		\node[
			heading,
			text width=7.1cm
		] at (3.85,4.45)
		{(a) Two-input relay network};

		\node[nodebox,minimum height=1.8cm]
		(A1) at (1.0,2.85) {Alice};

		\node[nodebox,minimum height=1.8cm]
		(R1) at (3.85,2.85) {Relay};

		\node[nodebox,minimum height=1.8cm]
		(B1) at (6.7,2.85) {Bob};

		\draw[channel]
		([yshift=5mm]A1.east)
		-- node[above] {$a$}
		([yshift=5mm]R1.west);

		\draw[channel]
		([yshift=-5mm]A1.east)
		-- node[above] {$a+m$}
		([yshift=-5mm]R1.west);

		\draw[channel]
		([yshift=5mm]R1.east)
		-- node[above] {$f_1(\mathbf{x})$}
		([yshift=5mm]B1.west);

		\draw[channel]
		([yshift=-5mm]R1.east)
		-- node[above] {$f_2(\mathbf{x})$}
		([yshift=-5mm]B1.west);

		\node at (3.85,1.50)
		{$\mathbf{x}=(x_1,x_2)=(a,a+m)$};

		\node[description] at (3.85,0.95)
		{Two outputs recover one differential message};

		\node[heading] at (3.85,0.40)
		{$m=x_2-x_1$};

		\end{scope}

		\begin{scope}[xshift=8cm]

		\draw[
			rulegray,
			rounded corners=3pt
		]
		(0,0) rectangle (7.7,4.8);

		\node[
			heading,
			text width=7.1cm
		] at (3.85,4.45)
		{(b) Multi-input relay network};

		\node[nodebox,minimum height=2.2cm]
		(A2) at (1.0,2.85) {Alice};

		\node[nodebox,minimum height=2.2cm]
		(R2) at (3.85,2.85) {Relay};

		\node[nodebox,minimum height=2.2cm]
		(B2) at (6.7,2.85) {Bob};

		\draw[channel]
		([yshift=8mm]A2.east)
		-- node[above] {$a$}
		([yshift=8mm]R2.west);

		\draw[channel]
		([yshift=2mm]A2.east)
		-- node[above] {$a+m_2$}
		([yshift=2mm]R2.west);

		\draw[channel]
		([yshift=-8mm]A2.east)
		-- node[above] {$a+m_t$}
		([yshift=-8mm]R2.west);

		\node at (2.42,2.65) {$\vdots$};

		\draw[channel]
		([yshift=8mm]R2.east)
		-- node[above] {$f_1(\mathbf{x})$}
		([yshift=8mm]B2.west);

		\draw[channel]
		([yshift=2mm]R2.east)
		-- node[above] {$f_2(\mathbf{x})$}
		([yshift=2mm]B2.west);

		\draw[channel]
		([yshift=-8mm]R2.east)
		-- node[above] {$f_s(\mathbf{x})$}
		([yshift=-8mm]B2.west);

		\node at (5.28,2.65) {$\vdots$};

		\node at (3.85,1.50)
		{$\mathbf{x}=(a,a+m_2,\ldots,a+m_t)$};

		\node[description] at (3.85,0.95)
		{$s$ outputs recover $t-1$ differential messages};

		\node[heading] at (3.85,0.40)
		{$\mu(\mathbf{x})
		=(x_2-x_1,\ldots,x_t-x_1)$};

		\end{scope}

\begin{scope}

\draw[
    blue!30,
    fill=blue!4,
    rounded corners=3pt
]
(0,-3.15) rectangle (5.1,-0.35);

\node[
    heading,
    text width=4.8cm,
    align=center
] at (2.55,-0.78)
{\small {Coordinate-line repetition}};

\draw[blue!20]
(0.25,-1.12) -- (4.85,-1.12);

\node[
    font=\footnotesize,
    align=center,
    text width=4.55cm
] at (2.55,-2.15)
{\linespread{1.15}\selectfont
Every coordinate line contains repeated
entries, preventing a single output from
uniquely determining the differential
message in all cases.};

\end{scope}

\begin{scope}[xshift=5.3cm]

\draw[
    blue!30,
    fill=blue!4,
    rounded corners=3pt
]
(0,-3.15) rectangle (5.1,-0.35);

\node[
    heading,
    text width=4.8cm,
    align=center
] at (2.55,-0.78)
{\small {Optimal differential coding}};

\draw[blue!20]
(0.25,-1.12) -- (4.85,-1.12);

\node[
    font=\footnotesize,
    align=center,
    text width=4.55cm
] at (2.55,-2.15)
{\linespread{1.15}\selectfont
For $t\geq 3$, joint coding attains the
lower bound $s=t-1$, using $50\%$ fewer
outputs than separate two-input coding.};

\end{scope}

\begin{scope}[xshift=10.6cm]

\draw[
    blue!30,
    fill=blue!4,
    rounded corners=3pt
]
(0,-3.15) rectangle (5.1,-0.35);

\node[
    heading,
    text width=4.8cm,
    align=center
] at (2.55,-0.78)
{\small {Full input recovery}};

\draw[blue!20]
(0.25,-1.12) -- (4.85,-1.12);

\node[
    font=\footnotesize,
    align=center,
    text width=4.55cm
] at (2.55,-2.15)
{\linespread{1.15}\selectfont
Under mutual $t$-orthogonality,
any $t$ unerased outputs uniquely
determine the full input vector.};

\end{scope}

		\end{tikzpicture}%
	}
	\caption{Two-input and multi-input shared-randomness
	relay networks. For $t\geq 3$, optimal joint coding
	recovers all $t-1$ differential messages using
	$t-1$ outputs. Mutually $t$-orthogonal anti-Latin
	hypercubes further enable full input recovery
	from any $t$ unerased outputs.}
	\label{fig:net-cn}
\end{figure}
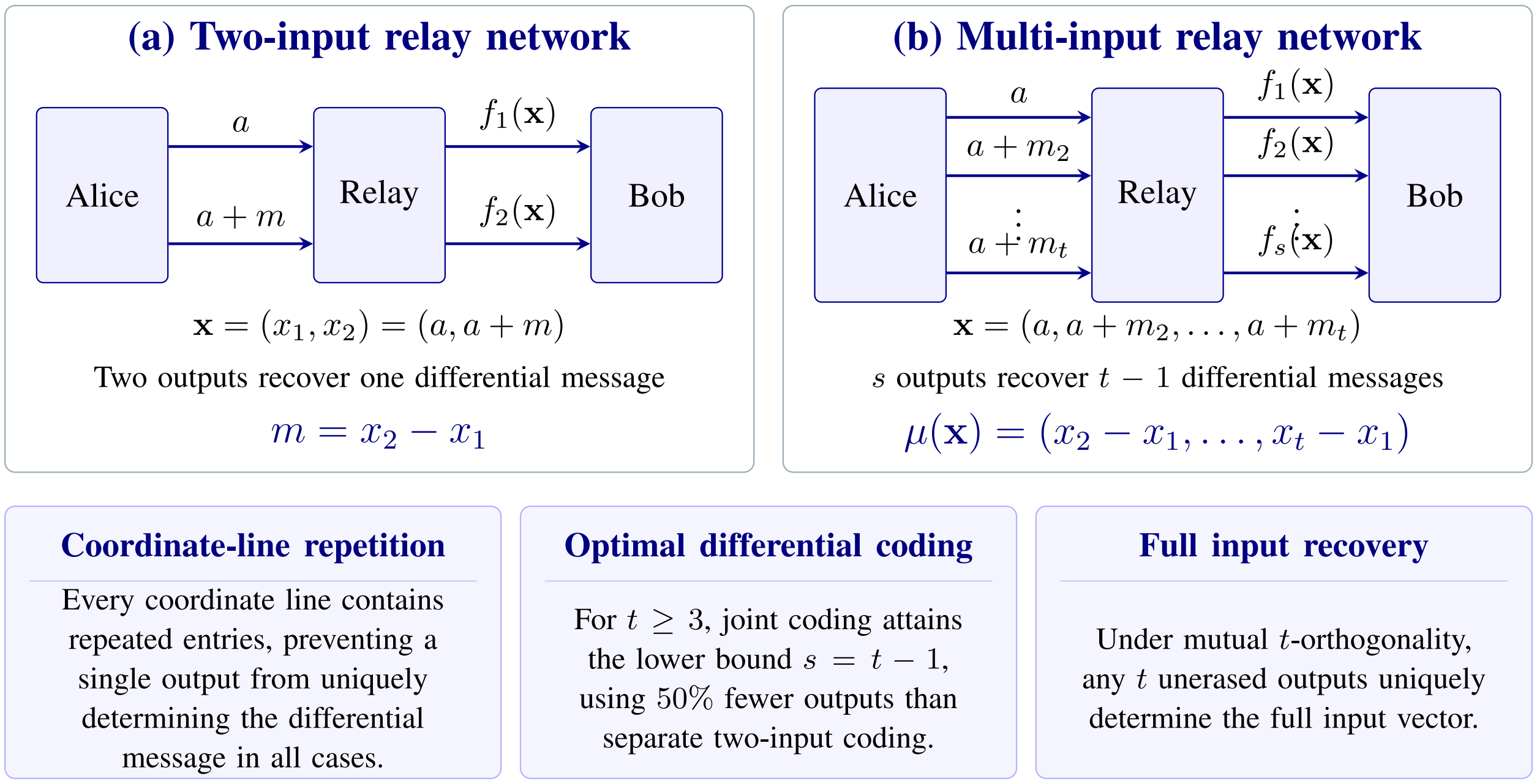

Figure~\ref{fig:net-cn} compares the structure and information-recovery capability of single-hop shared-randomness relay networks with two and multiple input channels. Compared with separately encoding each differential message, joint coding can reduce the required number of output channels from $2(t-1)$ to $t-1$ while satisfying the coordinate-line repetition condition, provided that an optimal differential coding scheme exists. On the other hand, when the relay encoding functions correspond to a family of mutually $t$-orthogonal anti-Latin hypercubes, the legitimate receiver can reconstruct the full input vector from the correct symbols on any $t$ output channels, thereby improving the network's resilience against partial output-channel failures.

\subsection{Contributions}
Let $k\ge t$. An orthogonal array $\mathrm{OA}(N,k,d,t)$ has $N$ rows, $k$ columns, and entries taken from an alphabet of size $d$; for any choice of $t$ columns, every ordered $t$-tuple occurs exactly $\lambda=N/d^t$ times. The parameter $t$ is called the strength and $\lambda$ the index. Define
\[
T_t(d)=\max\{k:\mathrm{OA}(d^t,k,d,t)\text{ exists}\},
\]
the maximum number of columns of a $d$-level orthogonal array of strength $t$ and index one.

Let $M_t(d)$ denote the maximum number of mutually $t$-orthogonal line-type anti-Latin hypercubes of order $d$ and dimension $t$. By the definition of mutual $t$-orthogonality, if $k$ such anti-Latin hypercubes are mutually $t$-orthogonal, unfolding each as a column yields an $\mathrm{OA}(d^t,k,d,t)$. Consequently,
\[
M_t(d)\leq T_t(d).
\]
The known two-dimensional result of Aoyama et al.~\cite{aoyama} gives $M_2(3)=T_2(3)-1$ and $M_2(d)=T_2(d)$ for $d\ge 4$, since $T_2(d)=N_L(d)+2$. The present work extends the extremal question to dimensions $t\ge 3$. In particular, the higher-dimensional row-permutation argument generalizes the probabilistic rearrangement method for anti-Latin squares.

The main results of this paper are summarized as follows.

\begin{enumerate}
	\item We determine the minimum number of output channels required for a shared-randomness single-hop relay network subject to decodability and coordinate-line repetition. For any integer $d\ge 3$, two output channels are necessary when $t=2$, whereas $t-1$ output channels are necessary when $t\ge 3$. These minima can be achieved by encoding functions satisfying global balance in both cases.

	\item We present constructions for three-dimensional line-type anti-Latin hypercubes and derive an upper bound on the number of mutually $3$-orthogonal anti-Latin hypercubes using the column bound for orthogonal arrays. Moreover, we prove that
	\[
	M_3(d)=T_3(d)
	\]
	for every integer $d\ge 3$. This shows that the coordinate-line repetition condition does not reduce the maximum size of a mutually orthogonal family in the three-dimensional setting.

	\item For all integers $t>3$ and $d\geq3$, we construct $t+1$ mutually $t$-orthogonal line-type anti-Latin hypercubes of order $d$ and dimension $t$, and give explicit sufficient conditions under which
	\[
	M_t(d)=T_t(d).
	\]

	\item We discuss applications of anti-Latin hypercubes to four-element direction finding, synchrophasor monitoring, and quantum entangled-state construction. Concrete examples illustrate the advantage of high-dimensional joint coding in reducing communication overhead, as well as the feasibility of using face-balanced anti-Latin hypercubes together with phase-cancellation mechanisms to construct multipartite uniform quantum states.
\end{enumerate}

\renewcommand{\thesubsection}{\thesection.\arabic{subsection}}
\section{Minimum number of output channels required for differential message recovery}

Consider a shared-randomness single-hop relay network with $t$ input channels and $s$ output channels. Let $s_{\min}(d,t)$ denote the minimum number of output channels needed to recover the original differential message vector under decodability and coordinate-line repetition, i.e., the minimum number of encoding functions
\[
f_1,\ldots,f_s:\mathbb Z_d^t\longrightarrow\mathbb Z_d
\]
satisfying these two conditions. Since the message vector lies in $\mathbb Z_d^{t-1}$, there are $d^{t-1}$ distinct message vectors, while $s$ output channels can produce at most $d^s$ distinct output vectors. Decodability requires that the output sets corresponding to distinct message vectors are pairwise disjoint, so
\[
d^s\ge d^{t-1},
\]
which gives
\[
s_{\min}(d,t)\ge t-1.
\]

We now determine the exact value of $s_{\min}(d,t)$ under the coordinate-line repetition constraint.

\begin{theorem}\label{net:min}
	For all integers $d\ge 3$ and $t\ge 2$,
	\[
	s_{\min}(d,t)=
	\begin{cases}
	2, & t=2,\\
	t-1, & t\ge 3.
	\end{cases}
	\]
	Moreover, these minima can be attained by encoding functions satisfying global balance. In particular, when $t\ge 3$, the encoding and decoding procedures of the meeting the counting bound differential coding scheme constructed in this paper require only $O(t)$ modular arithmetic operations and conditional tests.
\end{theorem}

Thus, when the relay has only two input channels, the coordinate-line repetition condition increases the minimum number of output channels required for message recovery by one compared with the counting lower bound. When there are at least three input channels, the counting lower bound remains achievable even under the coordinate-line repetition constraint. Table~\ref{tab:net-cn} compares the numbers of output channels for the joint coding scheme and the separate scheme that encodes each differential message using a decodable anti-Latin square pair.

\paragraph{Message ambiguity under single-output-symbol observation}
Suppose an adversary Eve eavesdrops on $t-1$ input channels, omitting the $i$-th one, together with the $j$-th output channel, and does not tamper with the transmission. Eve then knows the partial input vector
\[
\mathbf{x}_{-i}
=(x_1,\ldots,x_{i-1},x_{i+1},\ldots,x_t)
\]
and the output symbol $y_j=f_j(\mathbf{x})$, while the coordinate $x_i$ remains unknown.

For a fixed $\mathbf{x}_{-i}$, coordinate-line repetition guarantees the existence of two distinct input vectors $\mathbf{u},\mathbf{v}\in\ell_i(\mathbf{x}_{-i})$ such that
$f_j(\mathbf{u})=f_j(\mathbf{v})$.
Since the message map $\mu$ restricted to any coordinate line is injective,
$\mu(\mathbf{u})\neq\mu(\mathbf{v})$.
This shows that for any known partial input and any eavesdropped output channel, there exists at least one output symbol for which Eve cannot uniquely determine the underlying message vector. Consequently, Eve cannot correctly decode all possible input vectors from such observations alone.

Further, suppose the unknown coordinate $x_i$ is uniformly distributed over $\mathbb Z_d$ conditioned on $\mathbf{x}_{-i}$. Let
\[
r=\left|f_j\bigl(\ell_i(\mathbf{x}_{-i})\bigr)\right|
\]
denote the number of distinct values taken by $f_j$ on the coordinate line $\ell_i(\mathbf{x}_{-i})$. For each $b\in f_j(\ell_i(\mathbf{x}_{-i}))$, define
\[
n_b=
\left|\{\mathbf{u}\in\ell_i(\mathbf{x}_{-i}):
f_j(\mathbf{u})=b\}\right|.
\]
Clearly $n_b\ge 1$ and 
$
\sum_{b\in f_j(\ell_i(\mathbf{x}_{-i}))}n_b=d.
$

Because the unknown input symbol is uniform over $\mathbb Z_d$, the probability that Eve observes output symbol $b$ is $n_b/d$. Since $\mu$ is injective on this coordinate line, the $n_b$ input vectors mapping to $b$ correspond to $n_b$ distinct and equally likely message vectors. Therefore, the maximum probability that Eve correctly guesses the message vector after observing $b$ is $1/n_b$.

By the law of total probability, the maximum probability that Eve correctly guesses the message vector is
\[ 
P_{\mathrm{guess}}
 =\sum_{b\in f_j(\ell_i(\mathbf{x}_{-i}))}
\frac{n_b}{d}\cdot\frac{1}{n_b} 
 =\frac{r}{d}. 
\]
Coordinate-line repetition implies $r\le d-1$, so
\[
P_{\mathrm{guess}}
\le 1-\frac{1}{d}.
\]
Equivalently, the minimum error probability for Eve's guess satisfies
\[
P_{\mathrm{error}}
=1-P_{\mathrm{guess}}
\ge\frac{1}{d}.
\]

It should be emphasized that coordinate-line repetition only guarantees the existence of at least one output symbol with message ambiguity on each coordinate line; it does not imply that every output symbol corresponds to multiple distinct messages. Moreover, the upper bound on the guessing success probability relies on the assumption that the unknown input symbol is conditionally uniformly distributed. If the message vector is uniform over $\mathbb Z_d^{t-1}$ and independent of the uniform shared randomness $a$, then the bijectivity of $(a,\mathbf m)\mapsto\mathbf{x}$ ensures that $\mathbf x$ is uniform over $\mathbb Z_d^t$, and the assumption holds. Uniformity and independence of $a$ alone do not suffice for this. For general prior distributions, a positive error probability inferred from a collision on the line requires at least one colliding pair of inputs to have positive conditional probability. If information leakage is quantified further using mutual information or related measures, the distribution of the input vector and the output information available to Eve must be taken into account. Moreover, when $t\ge 3$, knowledge of $t-1$ input coordinates already determines $t-2$ independent relative differences among those coordinates. The guessing-probability bound quantifies the remaining ambiguity of the full differential message under the stated conditional distribution.

\paragraph{Number of output channels and failure tolerance}
Consider a shared-randomness single-hop relay network with $t$ input channels, where the target message vector is
\[
\mathbf{m}=(x_2-x_1,\ldots,x_t-x_1).
\]
For $d\ge 3$, by the existence result for decodable anti-Latin square pairs due to Hayashi and Cai~\cite{hayashi}, a pair of decodable anti-Latin squares can encode each input pair $(x_1,x_i)$ for $2\le i\le t$, and the differential message $x_i-x_1$ can be recovered from the two corresponding output symbols. Consequently, separate encoding of the $t-1$ differential messages requires $2(t-1)$ output channels.

It is worth noting that the separate encoding scheme fits within the network coding framework developed in this paper by extending the domain of each constituent encoding function from $\mathbb Z_d^2$ to $\mathbb Z_d^t$. The two encoding functions intended to recover $x_i-x_1$ depend only on $x_1$ and $x_i$. Therefore, the corresponding arrays inherit the row and column repetition properties of anti-Latin squares along the first and $i$-th coordinate directions, while they are constant on coordinate lines aligned with the remaining directions. Hence the separate encoding scheme also satisfies decodability and coordinate-line repetition and serves as a natural benchmark for the joint coding scheme.

In contrast, Theorem~\ref{net:min} shows that for all $d\ge 3$ and $t\ge 3$, joint coding recovers all differential messages using only $t-1$ output channels, with encoding functions satisfying both coordinate-line repetition and global balance. Since this number attains the counting lower bound, the joint coding scheme is meeting the counting bound. Compared with the separate encoding scheme, it reduces the number of output channels by $t-1$, i.e., by $50\%$. This percentage compares only the number of output channels over the same alphabet in these two schemes.

On the other hand, if the legitimate receiver Bob needs to recover not merely the message vector but the full input vector, encoding functions corresponding to mutually $t$-orthogonal anti-Latin hypercubes may be used. Suppose the relay employs $k$ such encoding functions. By mutual $t$-orthogonality, provided the transmission is untampered, Bob can uniquely reconstruct the full input vector from the correctly received symbols on any $t$ output channels. The scheme therefore tolerates the failure of up to $k-t$ output channels, assuming the positions of the failed channels are known.

By Theorem~\ref{universal}, for every integer $d\ge 3$, there exist $t+1$ mutually $t$-orthogonal encoding functions, so the resulting coding scheme tolerates the failure of any single output channel. In particular, by Theorem~\ref{field}, when $t=3$ and $d=5$, there exist six mutually $3$-orthogonal anti-Latin hypercubes. Accordingly, even if any three output channels fail, Bob can still reconstruct the full input vector from the correct symbols on the remaining three output channels.

Table~\ref{tab:net-cn} compares the different coding schemes in terms of the number of output channels and their information-recovery capability.

\begin{table}[!htbp]
	\centering
	\caption{Comparison of coding schemes in shared-randomness single-hop relay networks ($d\geq3$)}
	\label{tab:net-cn}
	\renewcommand{\arraystretch}{1.2}
	\begin{tabular}{lcc}
		\hline
		 & $t=2$ & $t\geq3$\\
		\hline
		Diff. msg. symbols to recover
		& $1$ & $t-1$\\
		Output channels (separate encoding)
		& $2$ & $2(t-1)$\\
		Min. output channels (joint encoding)
		& $2$ & $t-1$\\
		Reduction by joint encoding
		& $0$ & $t-1$\\
		Reduction ratio
		& $0$ & $50\%$\\
		Construction (tolerating 1 failure)
		& $3$ & $t+1$\\
		\hline
	\end{tabular}
\end{table}

\begin{example}
Take $d=5$, let the message vector be $\mathbf{m}=(2,3)$ and the shared randomness be $a=4$. Then the input vector sent by Alice to the relay is
\[
\mathbf{x}=(x_1,x_2,x_3)=(4,1,2).
\]
Write
\[
(u,v)=(x_2-x_1,x_3-x_1),
\]
and define an auxiliary variable
\[
e=e(u,v)=
\begin{cases}
1, & u+v\in\{0,1\},\\
0, & u+v\notin\{0,1\},
\end{cases}
\]
where all additions and subtractions are performed modulo $5$. The relay employs the following two encoding functions:
\[ 
f_1(\mathbf{x})=u+e, ~~~~~
f_2(\mathbf{x})=v-e. 
\]
Since $(u,v)=(2,3)$ and $u+v=0$, we have $e=1$. The output vector sent by the relay to Bob is therefore
\[
(y_1,y_2)
=(f_1(\mathbf{x}),f_2(\mathbf{x}))
=(3,2).
\]

Because $y_1+y_2=u+v=0$, Bob deduces $e=1$ and recovers the message vector
\[
(u,v)=(y_1-e,y_2+e)=(2,3).
\]

Now suppose the adversary Eve eavesdrops on the first two input channels and the first output channel, so she knows $(x_1,x_2)=(4,1)$ and $y_1=3$. Two distinct input vectors
\[
\mathbf{x}=(4,1,2),\qquad
\mathbf{x}'=(4,1,3)
\]
satisfy
\[
f_1(\mathbf{x})=f_1(\mathbf{x}')=3,
\]
while their corresponding message vectors are
\[
\mu(\mathbf{x})=(2,3),\qquad
\mu(\mathbf{x}')=(2,4).
\]
Hence Eve cannot uniquely determine the message from these observations. On the other hand,
\[
f_2(\mathbf{x})=2,\qquad
f_2(\mathbf{x}')=3,
\]
so Bob can distinguish the two message vectors using the two output symbols.
\end{example}

Let $n=t-1$, and let $\mathbf e_1,\dots,\mathbf e_n$ denote the standard basis vectors of $\mathbb Z_d^n$, with $\mathbf 1=(1,\dots,1)$. When the remaining inputs are fixed, increasing $x_i$ by $h$ for $i\ge 2$ shifts $\mu(\mathbf x)$ by $h\mathbf e_{i-1}$. Increasing $x_1$ by $h$ shifts $\mu(\mathbf x)$ by $-h\mathbf 1$. Thus $\mu$ maps each input coordinate line bijectively onto either a coordinate line or a cyclic diagonal inside the message space.

\begin{lemma}\label{net:blocks}
For any integer $d\ge 3$ and $n\in\{2,3\}$, there exists a bijection
\[
P_n:\mathbb Z_d^n\longrightarrow\mathbb Z_d^n
\]
such that the restriction of each coordinate function of $P_n$ to any coordinate line and any cyclic diagonal of the form
\[
\{(z_1+h,\dots,z_n+h):h\in\mathbb Z_d\}
\]
is non-injective, where $(z_1,\dots,z_n)\in\mathbb Z_d^n$.
\end{lemma}

\begin{IEEEproof}
We first treat the case $n=2$. For any $(a,b)\in\mathbb Z_d^2$, define an auxiliary variable
\[
e_2(a,b)=
\begin{cases}
1, & a+b\in\{0,1\},\\
0, & a+b\notin\{0,1\}.
\end{cases}
\]
Define the mapping
\begin{equation}\label{net:pair}
P_2(a,b)
=\big(a+e_2(a,b),\,b-e_2(a,b)\big).
\end{equation}
Since $P_2$ preserves the sum of the two components, $u+v=a+b$ whenever $(u,v)=P_2(a,b)$. Consequently, $e_2(u,v)=e_2(a,b)$, and the inverse map is
\[
P_2^{-1}(u,v)
=\big(u-e_2(u,v),\,v+e_2(u,v)\big).
\]
This shows that $P_2$ is a bijection on $\mathbb Z_d^2$.

We now prove that each coordinate function of $P_2$ is non-injective when restricted to any coordinate line or any cyclic diagonal.

Let
\[
S=\{(a,b)\in\mathbb Z_d^2:a+b\in\{0,1\}\}.
\]
By the definition of $e_2$, the first component increases by $1$ and the second decreases by $1$ for points in $S$, while both components remain unchanged for points outside $S$.

On any coordinate line, one coordinate is fixed and the other runs over all elements of $\mathbb Z_d$, so the sum $a+b$ also runs over $\mathbb Z_d$. Hence each coordinate line intersects $S$ in exactly two points.

For a cyclic diagonal $\{(a+h,b+h):h\in\mathbb Z_d\},$ 
intersection with $S$ is governed by the equations 
$
a+b+2h=0,~ a+b+2h=1.
$ 
If $d$ is odd, $\gcd(2,d)=1$, so each equation has exactly one solution. If $d$ is even, exactly one of the two equations is solvable, and it has two solutions. Therefore every cyclic diagonal also meets $S$ in exactly two points.

In summary, on any coordinate line or cyclic diagonal, $e_2$ equals $1$ at exactly two positions and $0$ elsewhere.

Before the transformation, a coordinate projection on such a line is either constant or surjective onto $\mathbb Z_d$. If the original projection is constant, the two modified entries are shifted simultaneously and remain equal, so the transformed restriction is not injective. If the original projection is surjective, the two affected points form a set $T$ with $|T|=2$. After adding or subtracting $1$ to both elements of $T$, injectivity would force $T+1=T$ or $T-1=T$. Since $1$ and $-1$ are generators of the cyclic group $\mathbb Z_d$, this would imply $T=\mathbb Z_d$, contradicting $|T|=2<d$.

Thus each coordinate function of $P_2$ is non-injective on every coordinate line and every cyclic diagonal.

Next consider $n=3$. For any $(a,b,c)\in\mathbb Z_d^3$, define
\[
e_3(a,b,c)=
\begin{cases}
1, & a+b-c=0,\\
0, & a+b-c\neq 0.
\end{cases}
\]
Set
\begin{equation}\label{net:triple}
\begin{aligned}
P_3(a,b,c)
=(a,b,c)+e_3(a,b,c)\,(1,1,2).
\end{aligned}
\end{equation}
The quantity $a+b-c$ is invariant:
{\small\[
\begin{aligned}
(a+b-c)+e_3(a,b,c)+e_3(a,b,c)-2e_3(a,b,c)=a+b-c.
\end{aligned}
\]}
Hence $e_3(u,v,w)=e_3(a,b,c)$ when $(u,v,w)=P_3(a,b,c)$, and the inverse is
\[
\begin{aligned}
P_3^{-1}(u,v,w)
=(u,v,w)-e_3(u,v,w)\,(1,1,2).
\end{aligned}
\]
Therefore $P_3$ is a bijection on $\mathbb Z_d^3$.

Let
\[
S'=\{(a,b,c)\in\mathbb Z_d^3:a+b-c=0\}.
\]
For points in $S'$, the three components are increased by $1$, $1$, and $2$, respectively; for points outside $S'$, they stay unchanged.

On any coordinate line, one coordinate varies over $\mathbb Z_d$ while the other two are fixed, so $a+b-c$ runs over all of $\mathbb Z_d$. Consequently, each coordinate line intersects $S'$ in exactly one point.

For a cyclic diagonal $
\{(a+h,b+h,c+h):h\in\mathbb Z_d\},$ 
we have $(a+h)+(b+h)-(c+h)=a+b-c+h.$ 
As $h$ varies over $\mathbb Z_d$, $a+b-c+h$ also runs over $\mathbb Z_d$, so every cyclic diagonal meets $S'$ in exactly one point.

Hence, on any coordinate line or cyclic diagonal, $e_3$ equals $1$ at exactly one position and $0$ at the remaining $d-1$ positions.

Before the transformation, a coordinate projection on such a line is either constant or surjective onto $\mathbb Z_d$. If it is constant, at least $d-1\ge 2$ entries remain unchanged after the transformation, so the restriction is not injective. If it is surjective, the transformation alters only one entry. Since $d\ge 3$ and $1,2$ are nonzero in $\mathbb Z_d$, the modified entry coincides with some unmodified entry, and the restriction is again non-injective.

Therefore each coordinate function of $P_3$ is non-injective on every coordinate line and every cyclic diagonal. The lemma follows.
\end{IEEEproof}

\begin{IEEEproof}[Proof of Theorem~\ref{net:min}]
Decodability implies that the output sets corresponding to distinct message classes are pairwise disjoint, so
\[
d^{t-1}\leq
\sum_{\mathbf{m}\in\mathbb Z_d^{t-1}}|F(D_{\mathbf{m}})|
=|F(\mathbb Z_d^t)|\leq d^s,
\]
which yields $s\geq t-1$. When $s=t-1$, all inequalities become equalities, so $|F(D_{\mathbf{m}})|=1$ for every $\mathbf{m}\in\mathbb Z_d^{t-1}$. Therefore there exists a permutation $P$ on $\mathbb Z_d^{t-1}$ such that $F=P\circ\mu$, where $\mu(\mathbf{x})=(x_2-x_1,\dots,x_t-x_1)$ is the message map defined earlier.

We first treat the case $t\ge 3$. Let $n=t-1$ and partition the coordinates of a message vector $\mathbf{m}=(m_2,\dots,m_t)\in\mathbb Z_d^n$ into disjoint groups. If $n$ is even, arrange them into $n/2$ pairs and apply the permutation $P_2$ from Lemma~\ref{net:blocks} to each pair. If $n$ is odd, group the first three coordinates into a triple and the remaining coordinates into $(n-3)/2$ pairs; apply $P_3$ to the triple and $P_2$ to each pair. Since the groups have disjoint coordinates, the direct product of these permutations defines a permutation $P$ on $\mathbb Z_d^n$. Write $P=(p_1,\dots,p_n)$, where $p_j:\mathbb Z_d^n\to\mathbb Z_d$ for $1\le j\le n$.

Consider any coordinate line in $\mathbb Z_d^n$. For the group containing the varying coordinate, Lemma~\ref{net:blocks} guarantees that every component function of the block containing the varying coordinate is non-injective on that line; the components from the other groups are constant. On the other hand, the projection of a cyclic diagonal 
$
\{(m_2+h,\dots,m_t+h):h\in\mathbb Z_d\}
$ 
onto each coordinate group is again a cyclic diagonal for that group. Applying Lemma~\ref{net:blocks} once more, every component function of $P$ is non-injective on every coordinate line and every cyclic diagonal.

Define the joint encoding map $F=P\circ\mu$, i.e.,
\[
f_j(\mathbf{x})
=p_j(x_2-x_1,\dots,x_t-x_1),
\qquad j\in [n].
\]
Fix all input symbols except $x_i$. If $2\le i\le t$, then the image $\mu(\mathbf{x})$ runs over a coordinate line in $\mathbb Z_d^n$. If $i=1$, then $\mu(\mathbf{x})$ runs over the cyclic diagonal
 $\{(x_2+h,\dots,x_t+h):h\in\mathbb Z_d\}.$ 
By the properties of $P$, each encoding function $f_j$ is non-injective on every coordinate line, satisfying coordinate-line repetition. Since $P$ is a permutation, $P^{-1}(F(\mathbf{x}))=\mu(\mathbf{x})$, so the scheme is decodable.

Moreover, bijectivity of $P$ implies that for every $b\in\mathbb Z_d$ and every $j\in [n]$,
\[
|\{\mathbf{m}\in\mathbb Z_d^n:p_j(\mathbf{m})=b\}|=d^{n-1}.
\]
Each message class contains exactly $d$ input vectors, so
\[
|\{\mathbf{x}\in\mathbb Z_d^t:f_j(\mathbf{x})=b\}|
=d\cdot d^{n-1}=d^{t-1},
\]
which means every encoding function satisfies global balance. Together with the counting lower bound, this gives $s_{\min}(d,t)=t-1$.

Computing $\mu(\mathbf{x})$ requires $t-1$. The permutation and its inverse on each group require only a constant number of modular operations and conditional tests. The number of groups is at most $(t-1)/2$, so encoding and decoding take $O(t)$ modular operations and conditional tests, counting one modular operation or conditional test as one computational step. If measured in bit operations, each modular addition, subtraction or comparison costs at most $O(\log d)$ bit operations.

Now consider $t=2$. If only one encoding function is used, the equality analysis above shows that there is a permutation $P$ on $\mathbb Z_d$ such that $f_1(x_1,x_2)=P(x_2-x_1)$. Fixing $x_1$ and letting $x_2$ vary over $\mathbb Z_d$, $f_1(x_1,x_2)$ also runs over all of $\mathbb Z_d$, contradicting coordinate-line repetition. Hence $s_{\min}(d,2)\ge 2$.

Take the permutation $P_2$ from Lemma~\ref{net:blocks} and set $F(\mathbf{x})=P_2(x_1,x_2)$. By the lemma, both components of $P_2$ satisfy coordinate-line repetition. Since $P_2$ is a permutation, Bob can recover the full input vector via its inverse and then obtain the message $m=x_2-x_1$. Bijectivity of $P_2$ also implies that each component attains each symbol exactly $d$ times on $\mathbb Z_d^2$, so both encoding functions satisfy global balance. Therefore $s_{\min}(d,2)=2$.
\end{IEEEproof}

\section{Full-input recovery and construction of mutually orthogonal anti-Latin hypercubes}

As observed earlier, a family of mutually $t$-orthogonal $d$-ary $t$-dimensional line-type anti-Latin hypercubes corresponds to an $\OA(d^t,k,d,t)$, so $M_t(d)\leq T_t(d)$. Note that row permutations of an orthogonal array preserve its orthogonality. Therefore, if a suitable row permutation can be chosen so that every column, when arranged as a hypercube indexed by $\mathbb Z_d^t$, satisfies the coordinate-line repetition condition, then one obtains a family of mutually $t$-orthogonal line-type anti-Latin hypercubes. The higher-dimensional problem is whether all columns of an index-one orthogonal array can be arranged simultaneously to satisfy the repetition condition on every coordinate line.

\begin{lemma}[\!\cite{bush}]\label{lem:Bush}
If an $\OA(d^t,k,d,t)$ exists with $d,t\ge 2$, then
\[
k\leq
\begin{cases}
t+1, & d\leq t,\\
d+t-1, & d>t,\ d \text{ even or } t=2,\\
d+t-2, & d>t\ge 3,\ d \text{ odd}.
\end{cases}
\]
\end{lemma}
In particular, for $t=3$ and $d\ge 3$, Lemma~\ref{lem:Bush} together with $M_3(d)\le T_3(d)$ gives
\[
M_3(d)\le T_3(d)\le
\begin{cases}
d+1, & d \text{ odd},\\
d+2, & d \text{ even}.
\end{cases}
\]

Following this idea, this section first investigates the relationship between $M_t(d)$ and $T_t(d)$ for $t=3$, and then discusses the construction of mutually orthogonal anti-Latin hypercubes for $t>3$, together with sufficient conditions for attaining the upper bound $T_t(d)$.

\subsection{Construction and maximum number of three-dimensional anti-Latin hypercubes}

\begin{theorem}\label{cubic-existence}
A balanced three-dimensional anti-Latin hypercube of order $d$ exists if and only if $d\ge 3$.
\end{theorem}

\begin{IEEEproof}
We first prove necessity. If $d=1$, every coordinate line contains only one entry, so the coordinate-line repetition condition fails trivially. If $d=2$, each coordinate line has two entries; coordinate-line repetition forces these two entries to coincide. Since any two positions can be connected by sequentially changing one coordinate at a time, the whole hypercube must be constant. This contradicts the global balance requirement that each of the two symbols appears exactly $2^2=4$ times. Hence $d\ge 3$ is necessary.

We now prove sufficiency. Let $d\ge 3$. For every $(x_1,x_2,x_3)\in\mathbb Z_d^3$, define
\[
e_3(x_1,x_2,x_3)=
\begin{cases}
1, & x_1+x_2-x_3=0,\\
0, & x_1+x_2-x_3\neq 0,
\end{cases}
\]
and set $f(x_1,x_2,x_3)=x_1+e_3(x_1,x_2,x_3)$.

Fix $x_2,x_3$ and let $x_1$ run over $\mathbb Z_d$. Then $e_3$ equals $1$ at exactly one position. The restriction of $f$ to this coordinate line is therefore obtained by a single nonzero perturbation of the full set $\mathbb Z_d$, so a repetition must occur. Similarly, when $x_1$ and one further coordinate are fixed, $e_3$ is $1$ at exactly one position, leaving $d-1$ entries equal to $x_1$. Since $d-1\ge 2$, the coordinate-line repetition condition holds.

On the other hand, for any $b\in\mathbb Z_d$, there are $d^2-d$ pairs $(x_2,x_3)$ with $e_3=0$ when $x_1=b$, and exactly $d$ pairs $(x_2,x_3)$ with $e_3=1$ when $x_1=b-1$. Consequently,
\[
|\{(x_1,x_2,x_3)\in\mathbb Z_d^3:f(x_1,x_2,x_3)=b\}|
=d^2-d+d=d^2.
\]
Thus $f$ satisfies global balance, and the corresponding array is a balanced three-dimensional anti-Latin hypercube of order $d$.
\end{IEEEproof}

\begin{theorem}\label{cubic-universal}
For every integer $d\ge 3$, there exist four mutually $3$-orthogonal balanced three-dimensional anti-Latin hypercubes of order $d$. In particular, $M_3(d)\ge 4$.
\end{theorem}

\begin{IEEEproof}
For any $\mathbf{x}=(x_1,x_2,x_3)\in\mathbb Z_d^3$, define the auxiliary variable
\[
e=e(x_1,x_2,x_3)=
\begin{cases}
1, & x_3=x_1+x_2,\\
0, & x_3\neq x_1+x_2.
\end{cases}
\]
Define the mapping
\[
\tau:\mathbb Z_d^3\longrightarrow\mathbb Z_d^3,\qquad
\mathbf{x}\longmapsto(x_1+2e,\,x_2-e,\,x_3+e).
\]
Write $(a,b,c)=\tau(\mathbf{x})$. Since $c-a-b=x_3-x_1-x_2$, the inverse map is
\[
\tau^{-1}(a,b,c)=
\begin{cases}
(a-2,\,b+1,\,c-1), & c=a+b,\\
(a,\,b,\,c), & c\neq a+b.
\end{cases}
\]
Hence $\tau$ is a permutation of $\mathbb Z_d^3$.

Define four encoding functions:
\[
\begin{aligned}
f_1(\mathbf{\mathbf{x}})&=a=x_1+2e,\\
f_2(\mathbf{\mathbf{x}})&=b=x_2-e,\\
f_3(\mathbf{\mathbf{x}})&=c=x_3+e,\\
f_4(\mathbf{\mathbf{x}})&=a+b+c=x_1+x_2+x_3+2e.
\end{aligned}
\]

We first show that the four corresponding hypercubes are mutually $3$-orthogonal. Because $\tau$ is a permutation, $(a,b,c)$ runs over all of $\mathbb Z_d^3$ as $\mathbf{x}$ does. Any three of $a,b,c,a+b+c$ uniquely determine the fourth, and therefore uniquely determine $(a,b,c)$. Consequently, the joint map formed by any three of these four encoding functions is a bijection on $\mathbb Z_d^3$. By the definition of mutual $3$-orthogonality, the four hypercubes are mutually $3$-orthogonal, and each is globally balanced.

It remains to verify the coordinate-line repetition condition for each encoding function. Fix any two of $x_1,x_2,x_3$ and let the remaining coordinate vary over $\mathbb Z_d$. The equation $x_3=x_1+x_2$ has exactly one solution, so $e$ equals $1$ at exactly one position on every coordinate line and $0$ elsewhere.

Consider the restrictions of $x_1$, $x_2$, $x_3$, and $x_1+x_2+x_3$ to an arbitrary coordinate line. The first three are either constant or surjective onto $\mathbb Z_d$, while the fourth is always surjective onto $\mathbb Z_d$. The four encoding functions modify one value on the line by adding $2$, $-1$, $1$, and $2$, respectively, leaving the rest unchanged. Since $d\ge 3$, these increments are nonzero in $\mathbb Z_d$.

If the original function is constant on the line, then after modification at least $d-1\ge 2$ entries remain equal. If the original function is surjective, the modified entry must coincide with some unmodified entry. Therefore, for each $1\le j\le 4$, the restriction of $f_j$ to any coordinate line is non-injective.

In summary, the four arrays defined by these encoding functions are mutually $3$-orthogonal balanced three-dimensional anti-Latin hypercubes of order $d$, so $M_3(d)\ge 4$.
\end{IEEEproof}

\begin{theorem}\label{field}
Let $q\ge 3$ be a prime power. Then
\[
 M_3(q)=
 \begin{cases}
 q+1,&q\text{ odd},\\
 q+2,&q\text{ even}.
 \end{cases}
\]
\end{theorem}
\begin{IEEEproof}
Let $q\ge 3$ be a prime power and let $\mathbb F_q$ be the finite field with $q$ elements. By Lemma~\ref{lem:Bush}, it suffices to construct $q+1$ mutually $3$-orthogonal three-dimensional anti-Latin hypercubes of order $q$ when $q$ is odd, and $q+2$ when $q$ is even. All arithmetic below is performed in $\mathbb F_q$.

For every $u\in\mathbb F_q$, define the linear function
\[
L_u(x_1,x_2,x_3)=x_1+ux_2+u^2x_3.
\]
The map $u\mapsto -u^2-u$ takes the same value at $u=0$ and $u=-1$, so it is not surjective. Hence there exists $\gamma\in\mathbb F_q$ such that 
$
u^2+u+\gamma\neq 0,\  u\in\mathbb F_q.
$ 
In particular, taking $u=0$ gives $\gamma\neq 0$.

Choose $\lambda\in\mathbb F_q\setminus\{0,-\gamma\}$. Such a $\lambda$ exists because $q\ge 3$. Set $\mathbf{r}=(\gamma,1,1)\in\mathbb F_q^3$, and define
\[
H=\{(x_1,x_2,x_3)\in\mathbb F_q^3:
x_1+\lambda x_2-(\gamma+\lambda)x_3=0\}.
\]
For any $\mathbf{x}=(x_1,x_2,x_3)\in\mathbb F_q^3$, define the auxiliary variable
\[
e(\mathbf{x})=
\begin{cases}
1, & \mathbf{x}\in H,\\
0, & \mathbf{x}\notin H,
\end{cases}
\]
and the map
\[
\tau:\mathbb F_q^3\longrightarrow\mathbb F_q^3,\qquad
\tau(\mathbf{x})=\mathbf{x}+e(\mathbf{x})\mathbf{r}.
\]
Since $\gamma+\lambda-(\gamma+\lambda)=0$, we have $\mathbf{r}\in H$. As $H$ is a linear subspace of $\mathbb F_q^3$, $H+\mathbf{r}=H$, so $\mathbf{x}\in H$ if and only if $\mathbf{x}+\mathbf{r}\in H$. Consequently, $e(\tau(\mathbf{x}))=e(\mathbf{x})$, and the inverse map is
\[
\tau^{-1}(\mathbf{y})
=\mathbf{y}-e(\mathbf{y})\mathbf{r},
\qquad \mathbf{y}\in\mathbb F_q^3.
\]
This shows that $\tau$ is a permutation of $\mathbb F_q^3$.

Write $(a,b,c)=\tau(\mathbf{x})$ and define the encoding functions
\[
\begin{aligned}
f_u(\mathbf{x})&=a+ub+u^2c,\qquad u\in\mathbb F_q,\\
f_\infty(\mathbf{x})&=c.
\end{aligned}
\]
When $q$ is even, add the further function $f_*(\mathbf{x})=b$, where $\infty$ and $*$ are indices distinct from the elements of $\mathbb F_q$.

We first prove mutual $3$-orthogonality. Since $\tau$ is a permutation, it is enough to show that the coefficient matrix of any three of these linear functions in $a,b,c$ is invertible.

The coefficient vectors of $f_u$, $f_\infty$, and $f_*$ are $(1,u,u^2)$, $(0,0,1)$, and $(0,1,0)$, respectively. For distinct $u,v,w\in\mathbb F_q$, the determinants (up to sign) for the coefficient matrix of any three chosen functions are as follows:
\[
\begin{array}{c|c}
\text{indices} & \text{determinant}\\ \hline
u,v,w & (v-u)(w-u)(w-v)\\
u,v,\infty & v-u\\
u,v,* & (v-u)^2\\
u,\infty,* & 1
\end{array}
\]
The last two cases arise only in characteristic $2$, where $v^2-u^2=(v-u)^2$. All these determinants are nonzero because nonzero elements of a finite field are invertible. Therefore the joint map of any three encoding functions is a bijection on $\mathbb F_q^3$, so the corresponding hypercubes are mutually $3$-orthogonal and each is globally balanced.

It remains to verify the coordinate-line repetition condition. Since $\lambda\notin\{0,-\gamma\}$, all three coefficients in the defining equation of $H$ are nonzero. Therefore, fixing any two coordinates and letting the remaining one run over $\mathbb F_q$, exactly one input vector lies in $H$. In other words, on every coordinate line, $e(\mathbf{x})$ equals $1$ at exactly one position and $0$ at the other $q-1$ positions.

From the definition of the encoding functions,
\[
\begin{aligned}
f_u(\mathbf{x})
&=x_1+ux_2+u^2x_3+(u^2+u+\gamma)e(\mathbf{x}),\\
f_\infty(\mathbf{x})
&=x_3+e(\mathbf{x}),\\
f_*(\mathbf{x})
&=x_2+e(\mathbf{x}),
\end{aligned}
\]
where the last function is considered only when $q$ is even. Since $u^2+u+\gamma\neq 0$, each encoding function differs from its underlying linear function by a nonzero correction at exactly one point on every coordinate line.

To be explicit, take any coordinate line and let $h\in\mathbb F_q$ denote the varying coordinate. The values of the linear function along this line can be written as $\alpha h+\beta$ for some $\alpha,\beta\in\mathbb F_q$. Let $h_0\in\mathbb F_q$ be the coordinate value at the unique point where the line intersects $H$, and let $\Delta\in\mathbb F_q\setminus\{0\}$ be the increment added to the encoding function at that point.

If $\alpha=0$, the linear function is constant equal to $\beta$ on the whole line. After the modification, at least $q-1\ge 2$ entries remain equal to $\beta$. If $\alpha\neq 0$, then
\[
\alpha h_0+\beta+\Delta
=\alpha(h_0+\alpha^{-1}\Delta)+\beta.
\]
Because $\Delta\neq 0$, we have $h_0+\alpha^{-1}\Delta\neq h_0$. Therefore the modified entry coincides with some unmodified entry on the line.

In all cases, the restriction of each encoding function to any coordinate line is non-injective, so the corresponding array is a balanced three-dimensional anti-Latin hypercube.

The construction yields $q+1$ mutually $3$-orthogonal balanced three-dimensional anti-Latin hypercubes when $q$ is odd, and $q+2$ when $q$ is even. Together with Lemma~\ref{lem:Bush}, this shows that the construction attains the corresponding upper bound, and hence
\[
M_3(q)=T_3(q)=
\begin{cases}
q+1, & q\text{ odd},\\
q+2, & q\text{ even}.
\end{cases}
\]
\end{IEEEproof}

\begin{theorem}\label{cubic-six}
$M_3(6)=T_3(6)=4$.
\end{theorem}
\begin{IEEEproof}
Theorem~\ref{cubic-universal} gives $M_3(6)\ge 4$. It remains to show $T_3(6)\le 4$.

Suppose that an $\OA(6^3,5,6,3)$ exists. Fix one value in a chosen column and take all rows having that value, then remove this column. The result is an $\OA(36,4,6,2)$. Using any two columns as row and column indices and the remaining two columns as the array entries, one would obtain a pair of mutually orthogonal Latin squares of order six. This contradicts the classical result that no pair of orthogonal Latin squares of order six exists, see~\cite{stinson}. Hence $T_3(6)\le 4$.

Combining the inequalities, $4\le M_3(6)\le T_3(6)\le 4$, so $M_3(6)=T_3(6)=4$.
\end{IEEEproof}

Let $B$ be an $\OA(d^3,k,d,3)$. By definition of an orthogonal array, each symbol of $\mathbb Z_d$ appears exactly $d^2$ times in every column of $B$. Fix one column of $B$ and choose $d$ distinct rows uniformly at random from the $d^3$ rows; there are $\binom{d^3}{d}$ possible choices. If the $d$ selected entries are all distinct, then exactly one row must be selected from the $d^2$ rows corresponding to each symbol, giving $(d^2)^d$ favorable selections. Therefore the probability that the $d$ chosen entries are distinct is 
$
p_d=(d^2)^d/\binom{d^3}{d},
$ 
and the probability that at least two entries coincide is $1-p_d$.

\begin{lemma}\label{random}
Let $d\ge 3$, $k\ge 3$. If an $\OA(d^3,k,d,3)$ exists and $3d^2 k p_d<1$, then $M_3(d)\ge k$.
\end{lemma}

\begin{IEEEproof}
Let $B$ be an $\OA(d^3,k,d,3)$. Index its rows by elements of $\mathbb Z_d^3$, and write $B_j(\mathbf{x})$ for the entry in row $\mathbf{x}$ and column $j$, where $\mathbf{x}\in\mathbb Z_d^3$ and $1\le j\le k$.

Choose a permutation $\sigma$ of $\mathbb Z_d^3$ uniformly at random, and define
\[
f_j(\mathbf{x}) = B_j(\sigma(\mathbf{x})), \qquad 1\le j\le k.
\]
Let $A_j$ denote the three-dimensional hypercube of order $d$ associated with the encoding function $f_j$. Since row permutations preserve the orthogonality of an orthogonal array, $A_1,\dots,A_k$ are mutually $3$-orthogonal, and each hypercube is globally balanced. We now prove that there exists a permutation $\sigma$ such that all these $k$ hypercubes satisfy the coordinate-line repetition condition.

For $1\le i\le 3$ and $\mathbf{a}\in\mathbb Z_d^2$, let $\ell_i(\mathbf{a})$ be the coordinate line obtained by fixing the other two coordinates to $\mathbf{a}$ and varying the $i$-th coordinate.

For each $1\le j\le k$, define the good event $G^{(i)}_{\mathbf{a},j}$ to be that the $d$ entries of $A_j$ along $\ell_i(\mathbf{a})$ contain at least one repeated value. Correspondingly, define the bad event $E^{(i)}_{\mathbf{a},j}$ to be that the $d$ entries on this coordinate line are all distinct. Clearly, these two events are complementary:
\[
E^{(i)}_{\mathbf{a},j} = (G^{(i)}_{\mathbf{a},j})^c.
\]

Since $\sigma$ is selected uniformly from all permutations, the image of the $d$ positions on $\ell_i(\mathbf{a})$ under $\sigma$ is a uniformly random $d$-element subset of $\mathbb Z_d^3$. By the definition of $p_d$ and the preceding counting argument,
\[
\Pr(E^{(i)}_{\mathbf{a},j}) = p_d,\qquad
\Pr(G^{(i)}_{\mathbf{a},j}) = 1-p_d.
\]

Let $\mathcal G$ be the event that every hypercube satisfies the coordinate-line repetition condition:
\[
\mathcal G
= \bigcap_{j=1}^{k}
\bigcap_{i=1}^{3}
\bigcap_{\mathbf{a}\in\mathbb Z_d^2}
G^{(i)}_{\mathbf{a},j}.
\]
Each hypercube has $d^2$ coordinate lines in each coordinate direction, so there are $3d^2$ coordinate lines per hypercube. By the union bound,
\[
 \Pr(\mathcal G)
 = 1-\Pr\left(
\bigcup_{j=1}^{k}
\bigcup_{i=1}^{3}
\bigcup_{\mathbf{a}\in\mathbb Z_d^2}
E^{(i)}_{\mathbf{a},j}
\right) 
 \ge 1-\sum_{j=1}^{k}\sum_{i=1}^{3}
\sum_{\mathbf{a}\in\mathbb Z_d^2}
\Pr(E^{(i)}_{\mathbf{a},j}) 
 = 1-3d^2 k p_d > 0.  
\]
Therefore, there exists a permutation $\sigma$ such that $A_1,\dots,A_k$ all satisfy the coordinate-line repetition condition. This yields $k$ mutually $3$-orthogonal balanced three-dimensional anti-Latin hypercubes of order $d$, so $M_3(d)\ge k$.
\end{IEEEproof}

\begin{theorem}\label{large}
For every integer $d\ge 11$, $M_3(d)=T_3(d)$.
\end{theorem}

\begin{IEEEproof}
\noindent\textbf{Probability upper bound.}
Take $k=T_3(d)$. By the Bush bound, $k\le d+2$. Lemma~\ref{random} shows that it suffices to prove $3d^2(d+2)p_d<1$. Rewrite the denominator as a falling factorial:
\begin{equation}
 p_d=\frac{d!}{d^d}\prod_{j=0}^{d-1}\left(1-\frac{j}{d^3}\right)^{-1}
 \leq\frac{d!}{d^d}\left(1-\frac{d-1}{2d^2}\right)^{-1}.
\end{equation}
The inequality follows by induction from $\prod(1-a_j)\ge 1-\sum a_j$ whenever $0\le a_j\le 1$.
Set $G(d)=3d^2(d+2)d!/d^d$ and $D(d)=1-(d-1)/(2d^2)$. A rational computation yields $G(11)/D(11)<689/1000<1$.

\noindent\textbf{Monotonicity.}
The ratio of consecutive terms is
\begin{equation}
 \begin{aligned}
 \frac{G(d+1)}{G(d)}
 &=\left(1+\frac1d\right)^{2-d}\frac{d+3}{d+2}
 \\ &\leq\frac{d(d+3)}{(d+1)(d+2)}<1\quad(d\ge 3).
 \end{aligned}
\end{equation}
For $d\ge 2$,
\[
\frac{d-1}{d^2}-\frac{d}{(d+1)^2}
=\frac{d^2-d-1}{d^2(d+1)^2}>0,
\]
so $D(d)$ is positive and increasing. Hence $G(d)/D(d)<1$ for all $d\ge 11$.
Lemma~\ref{random} supplies the lower bound, while the orthogonal array definition gives the reverse inequality.
\end{IEEEproof}

If the strict first-moment condition of Lemma~\ref{random} holds,
the rows may be placed deterministically using conditional expectations.
Suppose $r$ positions on a given line have already been filled.
If a repeat already occurs, the probability of the bad event for this line is zero.
Otherwise, let $S$ denote the set of symbols already used, and let $R$ be the remaining number of unused rows, with let $m_a$ be the number of these $R$ unused rows whose entry in the chosen column is $a$.
The conditional probability of completing the line without introducing a repeat is
\begin{equation}
 \frac{(d-r)!\prod_{a\notin S}m_a}{(R)_{d-r}},
\end{equation}
where $(R)_k = R(R-1)\cdots(R-k+1)$ and $(R)_0 = 1$.
At each step, choose the unused row that minimizes the sum of these probabilities.
Averaging over the candidate rows gives the current conditional expectation, so the sum does not increase.
The initial value is less than one, and at termination it is a nonnegative integer still less than one; hence it equals zero.
Thus, given the orthogonal array, a placement can be constructed by a deterministic procedure.

\begin{table}[!htbp]
	\centering
	\caption{Maximum number of mutually $3$-orthogonal anti-Latin hypercubes for small orders}
	\label{tab:small-orders}
	\renewcommand{\arraystretch}{1.2}
	\begin{tabular}{c|ccccccc}
		\hline
		$d$      & $3$ & $4$ & $5$ & $6$ & $7$ & $8$  & $9$  \\
		\hline
		$M_3(d)$ & $4$ & $6$ & $6$ & $4$ & $8$ & $10$ & $10$ \\
		\hline
	\end{tabular}
\end{table}

Table~\ref{tab:small-orders} lists the maximum numbers of mutually $3$-orthogonal three-dimensional anti-Latin hypercubes of order $d$ for $3\le d\le 9$.

\begin{theorem}\label{order-ten}
$4\le M_3(10)=T_3(10)\le 9$.
\end{theorem}

\begin{IEEEproof}
By Theorem~\ref{cubic-universal}, $M_3(10)\ge 4$.
Suppose that an $\OA(1000,k,10,3)$ exists. Choose one column and retain the $100$ rows in which its entry equals a fixed symbol. Deleting that column yields an $\OA(100,k-1,10,2)$ of index one. Taking any two of the remaining columns as the row and column indices of the squares and using each of the other $k-3$ columns for its entries gives $k-3$ mutually orthogonal Latin squares of order ten. According to \cite{tenmols}, the maximum number of mutually orthogonal Latin squares of order ten is at most $6$, so $k-3\le 6$, i.e., $T_3(10)\le 9$.

We now show $M_3(10)=T_3(10)$. Use the random row-permutation method of Lemma~\ref{random}: apply the same random row permutation to all columns of the orthogonal array, and identify each column with a three-dimensional hypercube of order ten. Fix one hypercube and let $\mathcal L$ be the set of all its coordinate lines, so $|\mathcal L|=300$. For each $\ell\in\mathcal L$, define the bad event $E_\ell$ that the ten entries on $\ell$ are all distinct. From the counting argument preceding Lemma~\ref{random},
\[
p:=\Pr(E_\ell)
=\frac{100^{10}}{\binom{1000}{10}}.
\]

First consider the probability of the intersection of bad events for two distinct lines. Each position belongs to three coordinate lines, and any two distinct coordinate lines share at most one position. The number of intersecting pairs is $1000\binom{3}{2}$. Therefore the number of disjoint pairs is
 $
\binom{300}{2}-1000\binom{3}{2}=41850.
$ 
Let $\ell_1,\ell_2\in\mathcal L$ be disjoint. Given $E_{\ell_1}$, each symbol occurs exactly $99$ times among the remaining $990$ positions, so
\[
\Pr(E_{\ell_2}\mid E_{\ell_1})
=\frac{99^{10}}{\binom{990}{10}}.
\]
For any positive integer $b$,
\[
\frac{b^{10}}{\binom{10b}{10}}
=\frac{10!}{10^{10}}
\prod_{h=0}^{9}
\left(1-\frac{h}{10b}\right)^{-1}.
\]
This expression is decreasing in $b$, so $\Pr(E_{\ell_2}\mid E_{\ell_1})\ge p$. By the conditional probability formula,
\[
\Pr(E_{\ell_1}\cap E_{\ell_2})
=\Pr(E_{\ell_1})\Pr(E_{\ell_2}\mid E_{\ell_1})
\ge p^2.
\]

Next consider any three distinct coordinate lines $\ell_1,\ell_2,\ell_3\in\mathcal L$. We determine the entries along these lines sequentially. Since any two distinct lines share at most one position, after fixing one or two earlier lines, the next line contains $j\in\{0,1,2\}$ already determined positions. If two of the already determined entries are equal, the next line cannot be all-distinct. Otherwise, the remaining $10-j$ positions on that line must receive the remaining $10-j$ distinct symbols. The number of unused rows is at least $980$, and each symbol occurs at most $100$ times among the remaining rows. Hence, given the rows chosen for the previously fixed positions, the probability that the bad event occurs on the next line is bounded above by
\[
u:=\max_{0\le j\le 2}
\frac{100^{10-j}}{\binom{980}{10-j}}.
\]
Set $m=10-j$, so $m\in\{8,9,10\}$, and let $A_m=100^m/\binom{980}{m}$. Comparing,
\[
\frac{A_9}{A_8}=\frac{900}{972}=\frac{25}{27}<1,\qquad
\frac{A_{10}}{A_8}=\frac{900\cdot 1000}{972\cdot 971}
=\frac{25000}{26217}<1.
\]
Thus $\max\{A_8,A_9,A_{10}\}=A_8$, so $u=100^8/\binom{980}{8}$. By the multiplicative rule for conditional probabilities,
\[
\Pr(E_{\ell_1}\cap E_{\ell_2}\cap E_{\ell_3})
\le pu^2.
\]

Let $E$ be the event that at least one coordinate line in this hypercube fails the repetition condition. By the third-order Bonferroni inequality,
\[
\begin{aligned}
\Pr(E)
&=\Pr\left(\bigcup_{\ell\in\mathcal L}E_\ell\right)\\
&\le
\sum_{\ell\in\mathcal L}\Pr(E_\ell)
-\sum_{\{\ell_1,\ell_2\}\subseteq\mathcal L}
\Pr(E_{\ell_1}\cap E_{\ell_2}) 
 \ +
\sum_{\{\ell_1,\ell_2,\ell_3\}\subseteq\mathcal L}
\Pr(E_{\ell_1}\cap E_{\ell_2}\cap E_{\ell_3})\\
&\le 300p-41850p^2+\binom{300}{3}pu^2.
\end{aligned}
\]
The last two sums run over all two-element and three-element subsets of $\mathcal L$, respectively. Because the term involving pairwise intersections carries a negative sign, using only the disjoint pairs still yields a valid upper bound.

Since $k\le 9$, apply the union bound over the $k$ hypercubes. The probability that at least one hypercube fails the coordinate-line repetition condition is at most
\[ 
 k\left(300p-41850p^2+\binom{300}{3}pu^2\right) 
 \le 9\left(300p-41850p^2+\binom{300}{3}pu^2\right) 
 <0.974356<1. 
\]
Therefore there exists a row permutation under which all $k$ hypercubes satisfy the coordinate-line repetition condition. Row permutations preserve the orthogonality of the orthogonal array, so we obtain $k$ mutually $3$-orthogonal balanced three-dimensional anti-Latin hypercubes of order ten.

In particular, taking $k=T_3(10)$ gives $M_3(10)\ge T_3(10)$. Together with $M_3(10)\le T_3(10)$, we conclude $M_3(10)=T_3(10)$.
\end{IEEEproof}

\begin{corollary}\label{cubic-all}
For every integer $d\ge 3$,
$
M_3(d)=T_3(d).
$
\end{corollary}

\begin{IEEEproof}
The result for $3\le d\le 9$ follows from the preceding small-order results.
The case $d=10$ is given by Theorem~\ref{order-ten}.
For $d\ge 11$, the conclusion follows from Theorem~\ref{large}.
\end{IEEEproof}

\subsection{Constructions and maximum numbers of higher-dimensional anti-Latin hypercubes}

We have proved that $M_3(d)=T_3(d)$ for every integer $d\ge 3$.
This shows that, in the three-dimensional setting, the coordinate-line repetition condition does not reduce the maximum number of mutually orthogonal hypercubes.
It is natural to ask, for general $t\ge 2$, for bounds on $M_t(d)$ and conditions under which the equality $M_t(d)=T_t(d)$ holds.

In this section, we first construct a family of mutually $t$-orthogonal anti-Latin hypercubes of size $t+1$, then establish general bounds for $M_t(d)$ and give sufficient conditions for attaining the upper bound $T_t(d)$. 

\begin{theorem}\label{universal}
For all integers $d\ge 3$ and $t\ge 2$, $M_t(d)\ge t+1$.
\end{theorem}

\begin{IEEEproof}
First choose a vector $\mathbf{r}=(r_1,\dots,r_t)\in\mathbb Z_d^t$ such that $r_i\neq 0$ for all $i\in[t]$ and $r_1+\cdots+r_{t-1}=r_t=1$.
If $t-1$ is odd, take $(r_1,\dots,r_{t-1})$ to consist of one $1$ and $(t-2)/2$ pairs $(1,-1)$.
If $t-1$ is even, take $(r_1,\dots,r_{t-1})$ to consist of one pair $(2,-1)$ and $(t-3)/2$ pairs $(1,-1)$.
Since $d\ge 3$, all components of this vector are nonzero and satisfy the required conditions.

Let
\[
H=\{(x_1,\dots,x_t)\in\mathbb Z_d^t:
x_t=x_1+\cdots+x_{t-1}\}.
\]
Then $H$ is a subgroup of $\mathbb Z_d^t$ and $\mathbf{r}\in H$, so $H+\mathbf{r}=H$.
For any $\mathbf{x}\in\mathbb Z_d^t$, define
\[
\tau(\mathbf{x})=
\begin{cases}
\mathbf{x}+\mathbf{r}, & \mathbf{x}\in H,\\
\mathbf{x}, & \mathbf{x}\notin H.
\end{cases}
\]
Clearly, $\tau$ is a permutation on $\mathbb Z_d^t$, with inverse
\[
\tau^{-1}(\mathbf{y})=
\begin{cases}
\mathbf{y}-\mathbf{r}, & \mathbf{y}\in H,\\
\mathbf{y}, & \mathbf{y}\notin H.
\end{cases}
\]

Write $\mathbf{y}=(y_1,\dots,y_t)=\tau(\mathbf{x})$.
Define $t+1$ $t$-dimensional hypercubes of order $d$ by
\begin{equation}\label{outputs}
A_i(\mathbf{x})=y_i\quad(i\in [t]),\qquad
A_{t+1}(\mathbf{x})=\sum_{i=1}^t y_i.
\end{equation}
Since $\tau$ is a permutation, and each coordinate function as well as the coordinate-sum function takes every symbol in $\mathbb Z_d$ exactly $d^{t-1}$ times, all these $t+1$ hypercubes are globally balanced.

We now verify the line-repetition condition.
By the definition of $H$, every coordinate line $\ell$ intersects $H$ in exactly one position.
For $1\le i\le t$, the coordinate function $x_i$ runs over all of $\mathbb Z_d$ on lines along the $i$-th direction and is constant on lines in the other directions.
Under the permutation $\tau$, exactly one entry on each coordinate line is shifted by $r_i$.

If the original entries on the line are all distinct, then because $r_i\neq 0$, the modified entry coincides with some unchanged entry.
If the original entries are all equal, then after modification there remain $d-1\ge 2$ equal entries.
Hence each $A_i$ satisfies the coordinate-line repetition condition.

For $A_{t+1}$, the sum $\sum_{i=1}^t x_i$ runs over all of $\mathbb Z_d$ on every coordinate line.
Under $\tau$, exactly one entry is increased by $\sum_{i=1}^t r_i=2\neq 0$.
Therefore the modified entry coincides with another entry on the line, so $A_{t+1}$ also satisfies the coordinate-line repetition condition.
Thus all $t+1$ hypercubes are balanced anti-Latin hypercubes.

It remains to verify mutual $t$-orthogonality.
Take any $t$ hypercubes from the collection.
If $A_{t+1}$ is not chosen, then the entries at a common position directly determine $\mathbf{y}$.
If some $A_j$ ($1\le j\le t$) is omitted, then
 $
y_j=A_{t+1}(\mathbf{x})
-\sum_{\substack{1\le i\le t\\i\neq j}}y_i
$ 
also determines $\mathbf{y}$ uniquely.
Since $\tau$ is a permutation, $\mathbf{x}=\tau^{-1}(\mathbf{y})$ is uniquely determined.
Therefore the joint mapping induced by any $t$ of these hypercubes is a bijection, i.e., $A_1,\dots,A_{t+1}$ are mutually $t$-orthogonal.
Consequently, $M_t(d)\ge t+1$.
\end{IEEEproof}

\begin{corollary}
Let $t\ge 2$ and $d\ge 1$ be integers.
A balanced anti-Latin hypercube of order $d$ in $t$ dimensions exists if and only if $d\ge 3$.
\end{corollary}

\begin{IEEEproof}
If $d\ge 3$, the existence follows from Theorem~\ref{universal}.

If $d=1$, every coordinate line contains only one entry, so the line-repetition condition fails.
If $d=2$, the line-repetition condition forces the two entries on every coordinate line to coincide.
Since any two points in $\mathbb Z_2^t$ can be connected by a sequence of single-coordinate changes, all entries in the hypercube must be equal, which contradicts global balance.
Hence no such hypercube exists for $d\le 2$.
\end{IEEEproof}

\begin{theorem}\label{general-upper}
For all integers $t\ge 2$ and $d\ge 3$,
{\small\[
t+1\le M_t(d)\le T_t(d)\le
\begin{cases}
t+1, & d\le t,\\
d+t-1, & d>t,\ d\text{ even or }t=2,\\
d+t-2, & d>t\ge 3,\ d\text{ odd}.
\end{cases}
\]}
In particular, if $3\le d\le t$, then $M_t(d)=T_t(d)=t+1$.
\end{theorem}

\begin{IEEEproof}
By Theorem~\ref{universal}, $M_t(d)\ge t+1$.
Combining this with $M_t(d)\le T_t(d)$ and Lemma~\ref{lem:Bush}, the stated inequalities follow.
In particular, when $3\le d\le t$, we have $t+1\le M_t(d)\le T_t(d)\le t+1$, so $M_t(d)=T_t(d)=t+1$.
\end{IEEEproof}

The preceding explicit construction gives a general lower bound for $M_t(d)$.
To obtain larger families of mutually $t$-orthogonal anti-Latin hypercubes, we now extend the random row-permutation method from the three-dimensional setting to the general case and present a sufficient condition for the equality $M_t(d)=T_t(d)$.

\begin{theorem}\label{general-random}
Let $t\ge 2$, $d\ge 3$, and suppose that an $\OA(d^t,k,d,t)$ exists. Define
\begin{equation}\label{ptd}
p_{t,d}=\frac{(d^{t-1})^d}{\binom{d^t}{d}}.
\end{equation}
If $td^{t-1}kp_{t,d}<1$, then $M_t(d)\ge k$.
In particular, if $td^{t-1}(d+t-1)p_{t,d}<1$, then $M_t(d)=T_t(d)$.
\end{theorem}

\begin{IEEEproof}
We use the random row-permutation method from Lemma~\ref{random}.
Take the elements of $\mathbb Z_d^t$ as row indices for the orthogonal array, and let $B_j$ denote the function corresponding to the $j$-th column, $1\le j\le k$.
Choose a permutation $\sigma$ of $\mathbb Z_d^t$ uniformly at random, and set $A_j(\mathbf{x})=B_j(\sigma(\mathbf{x}))$.
Since the same row permutation is applied to all columns, the resulting $k$ hypercubes are globally balanced and mutually $t$-orthogonal.

For each $1\le i\le t$, $\mathbf{a}\in\mathbb Z_d^{t-1}$ and $1\le j\le k$, define the bad event $E^{(i)}_{\mathbf{a},j}$ to be that the entries of $A_j$ on the coordinate line $\ell_i(\mathbf{a})$ are all distinct.
In each column of the orthogonal array, every symbol occurs exactly $d^{t-1}$ times.
The random row permutation maps the $d$ positions on a fixed coordinate line uniformly to every $d$-element subset of the $d^t$ row indices, so counting gives
\[
\Pr(E^{(i)}_{\mathbf{a},j})
=\frac{(d^{t-1})^d}{\binom{d^t}{d}}
=p_{t,d}.
\]

Let $\mathcal G$ be the event that all $k$ hypercubes satisfy the coordinate-line repetition condition.
Each hypercube has $td^{t-1}$ coordinate lines. By the union bound,
\[ 
\Pr(\mathcal G)
 =1-\Pr\left(
\bigcup_{j=1}^{k}
\bigcup_{i=1}^{t}
\bigcup_{\mathbf{a}\in\mathbb Z_d^{t-1}}
E^{(i)}_{\mathbf{a},j}\right) 
 \ge 1-\sum_{j=1}^{k}\sum_{i=1}^{t}
\sum_{\mathbf{a}\in\mathbb Z_d^{t-1}}
\Pr(E^{(i)}_{\mathbf{a},j}) 
 =1-td^{t-1}kp_{t,d}>0. 
\]
Therefore there exists a row permutation such that all $k$ resulting hypercubes satisfy the coordinate-line repetition condition, which yields $M_t(d)\ge k$.

In particular, if $td^{t-1}(d+t-1)p_{t,d}<1$, then by Theorem~\ref{general-upper},
\[
td^{t-1}T_t(d)p_{t,d}
\le td^{t-1}(d+t-1)p_{t,d}<1.
\]
Taking $k=T_t(d)$, the preceding argument gives $M_t(d)\ge T_t(d)$.
Together with $M_t(d)\le T_t(d)$, we obtain $M_t(d)=T_t(d)$.
\end{IEEEproof}

The random row-permutation argument is an existence result conditional on the availability of the underlying orthogonal array. The conditional-expectation construction above extends to arbitrary dimension under the same strict first-moment condition. Explicitly storing an array with $d^t$ rows and $k$ columns requires $kd^t$ symbols. The explicit differential-message scheme in Section II has a separate linear operation count.

\begin{remark}
When $t=3$, we have $p_{3,d}=p_d$, so the first assertion in Theorem~\ref{general-random} recovers Lemma~\ref{random}.
Observe also that
\[
p_{t,d}=\frac{d!}{d^d}
\prod_{h=0}^{d-1}\left(1-\frac{h}{d^t}\right)^{-1}.
\]
Since $t\ge 2$,
\[
\prod_{h=0}^{d-1}\left(1-\frac{h}{d^t}\right)^{-1}
\le\left(1-\frac1d\right)^{-d}\to e.
\]
By Stirling's formula, $d!/d^d\sim \sqrt{2\pi d}\,e^{-d}$.
Hence, for any fixed integer $t\ge 2$, as $d\to\infty$,
\[
td^{t-1}(d+t-1)p_{t,d}
=O\left(d^{t+\frac12}e^{-d}\right)\to 0.
\]
Theorem~\ref{general-random} then implies that, for any fixed dimension $t\ge 2$, $M_t(d)=T_t(d)$ whenever the order $d$ is sufficiently large.
\end{remark}

\begin{corollary}\label{eventual}
For any fixed integer $t\ge 2$, there exists an integer $d_0(t)$ such that $M_t(d)=T_t(d)$ whenever $d\ge d_0(t)$.
In particular, if
\begin{equation}\label{explicit-general}
\frac{td^{t-1}(d+t-1)d!}
{d^d\left(1-\dfrac{d-1}{2d^{t-1}}\right)}<1,
\end{equation}
then $M_t(d)=T_t(d)$.
\end{corollary}

\begin{IEEEproof}
From \eqref{ptd},
\[
p_{t,d}
=\frac{d!}{d^d}
\prod_{j=0}^{d-1}\left(1-\frac{j}{d^t}\right)^{-1}.
\]
Recall that for any $a_1,\dots,a_n\in[0,1]$,
$\prod_{j=1}^n(1-a_j)\ge 1-\sum_{j=1}^n a_j$.
Hence
\[
\prod_{j=0}^{d-1}\left(1-\frac{j}{d^t}\right)
\ge 1-\sum_{j=0}^{d-1}\frac{j}{d^t}
=1-\frac{d-1}{2d^{t-1}}.
\]
Since $t\ge 2$, the right-hand side exceeds $1/2$, so
\[
p_{t,d}\le
\frac{d!}{d^d}
\left(1-\frac{d-1}{2d^{t-1}}\right)^{-1}.
\]
Therefore, if \eqref{explicit-general} holds, then
$td^{t-1}(d+t-1)p_{t,d}<1$.
By Theorem~\ref{general-random}, $M_t(d)=T_t(d)$.

It remains to show that for fixed $t$, \eqref{explicit-general} holds for all sufficiently large $d$.
Set $a_d=d!/d^d$.
By the binomial theorem, $(1+1/d)^d\ge 2$, so
 $
\frac{a_{d+1}}{a_d}
=\left(\frac{d}{d+1}\right)^d
\le \frac12.
$ 
Together with $a_1=1$, this gives $a_d\le 2^{1-d}$.
Consequently,
\[
\frac{td^{t-1}(d+t-1)d!}
{d^d\left(1-\dfrac{d-1}{2d^{t-1}}\right)}
< td^{t-1}(d+t-1)2^{2-d}.
\]
For any fixed $t\ge 2$, the right-hand side tends to $0$ as $d\to\infty$.
Thus there exists an integer $d_0(t)$ such that \eqref{explicit-general} holds for all $d\ge d_0(t)$, and hence $M_t(d)=T_t(d)$.
\end{IEEEproof}

\begin{corollary}\label{eventual-explicit}
Let $B_t(d)$ denote the left-hand side of \eqref{explicit-general}.
For any integer $t\ge 2$, define
\[
D_t=\min\{d\ge\max\{3,t\}:B_t(d)<1\}.
\]
Then $M_t(d)=T_t(d)$ for all $d\ge D_t$.
\end{corollary}

\begin{IEEEproof}
By Corollary~\ref{eventual}, $D_t$ is well-defined.
We now show that $B_t(d)$ is decreasing in $d$ for $d\ge\max\{3,t\}$.

For $t=2$, $B_2(d)=4d^2d!/d^d$, so
\[
\frac{B_2(d+1)}{B_2(d)}
=\left(1+\frac1d\right)^{2-d}<1,
\]
which means $B_2(d)$ decreases for $d\ge 3$.

For $t\ge 3$, set
$G_t(d)=td^{t-1}(d+t-1)d!/d^d$. Then
\[
B_t(d)=G_t(d)
\left(1-\frac{d-1}{2d^{t-1}}\right)^{-1}.
\]
For all $d\ge t$,
\[ 
\frac{G_t(d+1)}{G_t(d)}
 =\left(1+\frac1d\right)^{t-1-d}
\frac{d+t}{d+t-1} 
 \le\frac{d(d+t)}{(d+1)(d+t-1)}<1. 
\]
Hence $G_t(d)$ is decreasing in $d$.
Next, let $h(x)=(x-1)/x^{t-1}$. Then
\[
h'(x)=\frac{t-1-(t-2)x}{x^t}<0,
\qquad x\ge t\ge 3.
\]
Thus $(d-1)/d^{t-1}$ decreases in $d$, so
$\left(1-(d-1)/(2d^{t-1})\right)^{-1}$ is also decreasing.
Therefore $B_t(d)$ decreases for $d\ge t$.

In summary, $B_t(d)\le B_t(D_t)<1$ for all $d\ge D_t$.
Corollary~\ref{eventual} then yields $M_t(d)=T_t(d)$.
\end{IEEEproof}

According to the definition of $D_t$, its concrete value can be determined by comparing
$2td^{2t-2}(d+t-1)d!$ and $d^d(2d^{t-1}-d+1)$.
Table~\ref{tab:threshold} lists $D_t$ for $2\le t\le 10$.

\begin{table}[!htbp]
	\centering
	\caption{Sufficient thresholds for $M_t(d)=T_t(d)$ in different dimensions}
	\label{tab:threshold}
	\renewcommand{\arraystretch}{1.2}
	\begin{tabular}{c|ccccccccc}
		\hline
		$t$   & 2 & 3  & 4  & 5  & 6  & 7  & 8  & 9  & 10\\
		\hline
		$D_t$ & 8 & 11 & 15 & 19 & 24 & 29 & 33 & 38 & 43\\
		\hline
	\end{tabular}
\end{table}

\begin{remark}
The values $D_t$ in Table~\ref{tab:threshold} are sufficient thresholds derived from \eqref{explicit-general} and need not be minimal for $M_t(d)=T_t(d)$ to hold.
For instance, for $t=3$, the table gives the sufficient threshold $11$, while our earlier results prove that $M_3(d)=T_3(d)$ for all $d\ge 3$.
\end{remark}

\section{Conclusions, applications and further problems}

\subsection{Summary of the present work}

Building on two-dimensional decodable anti-Latin squares, this paper establishes a shared-randomness relay network model with multiple input channels and investigates two classes of problems: differential message recovery and full input recovery.

Under the coordinate-line repetition condition, we prove that, for differential message recovery, the minimum number of output channels required to recover the differential message between two input channels is $2$ when $d\ge 3$.
When there are $t\ge 3$ input channels, a coding scheme with only $t-1$ output channels is constructed by blockwise permutation over the space of differential messages, which enables the recovery of all $t-1$ differential messages.
This construction attains the theoretical lower bound on the number of output channels, and every hypercube corresponding to an output satisfies both global balance and the coordinate-line repetition property.

For full input recovery, we study constructions and the maximum number of mutually orthogonal anti-Latin hypercubes.
In the three-dimensional setting, we combine explicit constructions with probabilistic arguments to show that $M_3(d)=T_3(d)$ for every integer $d\ge 3$.
For all integers $t\ge 2$ and $d\ge 3$, we construct $t+1$ mutually $t$-orthogonal balanced anti-Latin hypercubes of order $d$ in $t$ dimensions and establish bounds for $M_t(d)$.
We further apply the random row-permutation method to prove that for any fixed $t\ge 2$, $M_t(d)=T_t(d)$ holds whenever the order $d$ is sufficiently large, and provide computable sufficient thresholds for this equality.

These results also admit an interpretation from coding theory.
From $k$ mutually $t$-orthogonal anti-Latin hypercubes of order $d$, one obtains an $\OA(d^t,k,d,t)$.
Treating each row of this orthogonal array as a codeword yields a $d$-ary code $\mathcal{C}$ of length $k$ with $d^t$ codewords.
Owing to strength $t$ and index unity of the orthogonal array, any two distinct codewords agree in at most $t-1$ coordinate positions, so the minimum Hamming distance $\delta(\mathcal{C})$ is at least $k-t+1$.
On the other hand, the Singleton bound \cite{singleton} gives $|\mathcal{C}|\le d^{k-\delta(\mathcal{C})+1}$.
Together with $|\mathcal{C}|=d^t$, this yields $\delta(\mathcal{C})\le k-t+1$.
Consequently, $\delta(\mathcal{C})=k-t+1$, which means that $\mathcal{C}$ achieves the Singleton bound and is a maximum distance separable (MDS) code.

Therefore, the coding scheme derived from mutually $t$-orthogonal anti-Latin hypercubes not only ensures that the encoding function for each output channel satisfies the coordinate-line repetition condition, but also tolerates the failure of up to $k-t$ output channels when the failed positions are known; the full input can be recovered from any $t$ surviving output channels.

\subsection{Potential application in four-element direction-finding systems}

In array signal processing, angle-of-arrival (AoA) estimation is a technique for determining the incident direction of a signal from the relationships among signals received by multiple array elements.
For a uniform linear array, the signals received by different elements exhibit phase differences, which can be used to estimate the direction of arrival.

For example, Xhafa et al.~\cite{Xhafa2025AoA} conducted AoA estimation experiments using a four-element uniform linear array and 5G NR signals.
Taking the first element as the reference, they corrected the phase responses of the remaining elements using array calibration results.
Specifically, their calibrated array response vector in Equation (5) is
\[
\widehat{\boldsymbol{a}}(\phi)
=
\operatorname{diag}(\boldsymbol{\zeta}_{\phi})
\boldsymbol{a}(\phi),
\]
where
\[
\boldsymbol{a}(\phi)
=
\left(
1,
e^{-\mathrm{i}2\pi h\sin\phi/\lambda},
e^{-\mathrm{i}4\pi h\sin\phi/\lambda},
e^{-\mathrm{i}6\pi h\sin\phi/\lambda}
\right)^{\top}
\]
is the theoretical response vector of the four-element uniform linear array, $h$ is the separation between adjacent elements, $\lambda$ is the signal wavelength, and $\phi$ is the incident angle.
Moreover,
\[
\boldsymbol{\zeta}_{\phi}
=
\left(
1,e^{\mathrm{i}\widehat{b}_2},
e^{\mathrm{i}\widehat{b}_3},
e^{\mathrm{i}\widehat{b}_4}
\right)^{\top}
\]
is the phase-error correction vector obtained from array calibration, with $\widehat{b}_i$ denoting the phase correction term for the $i$-th element.
All vectors are column vectors, $\top$ denotes transposition, $\mathrm{i}^2=-1$, and $\operatorname{diag}(\mathbf v)$ stands for the diagonal matrix whose diagonal entries are the components of $\mathbf v$.

It can be seen that in this array response model, the response of the first element is normalized to $1$, and the responses of the other three elements are referenced to the first element.

In addition, Sheremet and Fokin~\cite{SheremetFokin2026AoA} built a four-element direction-finding testbed using two dual-channel Universal Software Radio Peripheral (USRP) devices and investigated multi-channel signal synchronization and direction-of-arrival estimation.
These studies demonstrate that joint processing of multi-element signals is a practical problem in array direction-finding systems, which provides the application context for the joint transmission of relative phase information considered in this paper.

Motivated by these works, we introduce a relay node between the array signal acquisition front end and a remote signal processor, and assume that the remote processor needs the phase-difference information of each element relative to the first element.

After appropriate calibration and signal processing, let the phases of the four elements be $\theta_1,\theta_2,\theta_3,\theta_4\in[0,2\pi)$.
To convert continuous phase information into information over a finite symbol set, partition the interval $[0,2\pi)$ into $d$ equal subintervals and define the phase-quantization map
\[
\mathsf Q_d:[0,2\pi)\longrightarrow\mathbb Z_d,\qquad
\mathsf Q_d(\theta)=
\left\lfloor\frac{d\theta}{2\pi}\right\rfloor.
\]
Write
\[
x_i=\mathsf Q_d(\theta_i),\qquad 1\le i\le 4.
\]
Then the phase information of the four elements can be represented by the input vector
 $
\mathbf{x}=(x_1,x_2,x_3,x_4)\in\mathbb Z_d^4.
$ 
Take the quantized phase $x_1$ of the first element as the common reference, and define the discrete phase differences of the remaining three elements relative to the first one by 
$
m_i=x_i-x_1,\  2\le i\le 4,$ 
where subtraction is performed in $\mathbb Z_d$.
Thus the discrete phase-difference vector to be recovered by the remote processor is
\[
\mathbf{m}
=(m_2,m_3,m_4)
=(x_2-x_1,x_3-x_1,x_4-x_1).
\]
Set $a=x_1$; the input vector can be equivalently written as
\[
\mathbf{x}=(a,a+m_2,a+m_3,a+m_4).
\]
This has the same differential representation as the shared-reference network coding model with four input channels described earlier.

Under this model, the encoding task of the relay node is to transmit the encoded information through as few output channels as possible, subject to the coordinate-line repetition condition, so that the remote processor can uniquely recover the discrete phase-difference vector $\mathbf{m}$ without recovering the individual quantized phases of the array elements.

It should be emphasized that the network coding model above is a potential application proposed in this paper for multi-element direction-finding systems.
The object of study is the joint transmission of discrete phase-difference information, rather than array calibration, phase quantization, or AoA estimation algorithms themselves.
The difference of quantized phases is generally not equal to the quantization of the phase difference.
Let $\Delta=2\pi/d$ and write $\theta_i=\Delta x_i+\varepsilon_i$ with $0\le\varepsilon_i<\Delta$.
Since
 $
(\theta_i-\theta_1)-\Delta(x_i-x_1)=\varepsilon_i-\varepsilon_1,
$ 
representing the relative phase by $\Delta m_i$ yields a circular error smaller than one quantization step $\Delta$.
Error-free recovery of the discrete difference imposes no requirement on the input distribution.
To apply the guessing-probability upper bounds from Section II, one must additionally verify that the actual phase data satisfy the required uniformity conditions.

\subsection{Differential relaying in synchrophasor monitoring}

In synchrophasor monitoring systems, phasor measurement units (PMUs) at different measurement points transmit measurement data to a phasor data concentrator (PDC). The concentrator aligns the measurements by timestamp and forwards the processed data to the control center. The control center can then monitor the operating state of the power grid using voltage phase-angle differences among different measurement points~\cite{DOE2016synchrophasor,NASPI2016phaseangle}.
In this context, the coding scheme proposed in this paper may be applied at the output side of the PDC, with the basic architecture illustrated in Figure~\ref{fig:pmu-relay}.

Suppose that the control center only needs the relative phase-angle information among three measurement points at the same time instant.
Quantize the voltage phase angles of the three points as $x_1,x_2,x_3\in\mathbb Z_d$, and take the quantized phase angle of the first point as the reference.
The differential message to be recovered by the control center is then
 $
\mu(\mathbf{x})=(x_2-x_1,x_3-x_1),
$ 
where $\mathbf{x}=(x_1,x_2,x_3)$.

Take $d=5$ as an example, and set $u=x_2-x_1$, $v=x_3-x_1$.
Following the binary block-permutation construction given earlier, the PDC sends two outputs
\[
U=u+e(u,v),\qquad V=v-e(u,v),
\]
with
\[
e(u,v)=
\begin{cases}
1, & u+v\in\{0,1\},\\
0, & u+v\notin\{0,1\}.
\end{cases}
\]
All arithmetic is performed in $\mathbb Z_5$.
After receiving $U$ and $V$, the control center computes $U+V=u+v$ to determine $e(u,v)$, and recovers the differential message as
\[
(u,v)=(U-e(u,v),V+e(u,v)).
\]

Suppose an adversary knows $x_1=4$ and $x_2=1$, and can only observe the first output channel $U=3$.
When $x_3=2$ and $x_3=3$, the corresponding differential messages are $(2,3)$ and $(2,4)$, respectively, while the first encoded output equals $3$ in both cases.
Hence the adversary cannot uniquely determine the differential message from this partial observation alone.
On the other hand, the second outputs are $2$ and $3$, so the control center, with both outputs, can distinguish the two cases and uniquely recover the differential message.

This example shows that when only relative phase angles are required at the control center, the proposed scheme encodes three input symbols into two output symbols and provides message ambiguity for the particular partial observation described above. Other observations can uniquely determine the missing input. For example, with $x_1=4$ and $x_2=1$, observing $V=0$ uniquely identifies the differential message $(2,0)$. The guessing-probability bound from Section II applies only when the unknown input symbol is conditionally uniform.
The choice $d=5$ is used only to illustrate the encoding and decoding procedure; the actual phase-angle quantization precision in a synchrophasor monitoring system should be selected according to the specific monitoring task.

\begin{figure}[!htbp]
	\centering
	\resizebox{\linewidth}{!}{%
		\begin{tikzpicture}[
		x=1cm,
		y=1cm,
		font=\small,
		station/.style={
			draw=blue!54!black,
			fill=blue!6,
			rounded corners=2pt,
			minimum width=2.5cm,
			minimum height=.65cm,
			align=center
		},
		terminal/.style={
			station,
			minimum width=3.0cm,
			minimum height=1.05cm
		},
		tap/.style={
			draw=orange!70!black,
			fill=orange!10,
			rounded corners=2pt,
			align=center,
			inner xsep=10pt,
			inner ysep=6pt
		},
		wire/.style={
			->,
			>=stealth,
			thick,
			draw=blue!56!black
		}
		]
		
		\node[station] (pmu1) at (1.3,4.6)
		{Point 1 (PMU)};
		\node[station] (pmu2) at (1.3,3.6)
		{Point 2 (PMU)};
		\node[station] (pmu3) at (1.3,2.6)
		{Point 3 (PMU)};
		
		\node[terminal] (pdc) at (6.3,3.6)
		{Phasor data concentrator (PDC)\\
			Time alignment and joint encoding};
		
		\node[terminal] (control) at (13.0,3.6)
		{Control center\\Recover differential message $(u,v)$};
		
		\draw[wire] (pmu1.east)
		-- node[above] {$x_1$}
		([yshift=10pt]pdc.west);
		
		\draw[wire] (pmu2.east)
		-- node[above] {$x_2$}
		(pdc.west);
		
		\draw[wire] (pmu3.east)
		-- node[below] {$x_3$}
		([yshift=-10pt]pdc.west);
		
		\draw[wire] ([yshift=10pt]pdc.east)
		-- coordinate[pos=.45] (tapU)
		node[pos=.75,above] {$U$}
		([yshift=10pt]control.west);
		
		\draw[wire] ([yshift=-10pt]pdc.east)
		-- node[pos=.75,below] {$V$}
		([yshift=-10pt]control.west);
		
		\node[tap] (observer) at (9.7,1.78)
		{Adversary\\
			Knows $x_1=4,\ x_2=1$\\
			Observes only $U=3$};
		
		\fill[orange!70!black] (tapU) circle (1.8pt);
		
		\draw[
		->,
		>=stealth,
		dashed,
		thick,
		orange!70!black
		]
		(tapU) -- (observer.north);
		
		\node[
		draw=blue!35,
		rounded corners=3pt,
		inner xsep=12pt,
		inner ysep=8pt
		] at (7.2,-.42) {%
			\renewcommand{\arraystretch}{1.3}%
			\begin{tabular}{c|c|c|c}
			Input $(x_1,x_2,x_3)$
			& Differential message $(u,v)$
			& Observed $U$
			& Received $(U,V)$ at control center\\
			\hline
			$(4,1,2)$ & $(2,3)$ & $3$ & $(3,2)$\\
			$(4,1,3)$ & $(2,4)$ & $3$ & $(3,3)$
			\end{tabular}
		};
		
		\end{tikzpicture}%
	}
	\caption{Example of differential relay coding in synchrophasor monitoring.
	Two distinct inputs yield different differential messages while sharing the same output $U$.
	The control center uses both $U$ and $V$ to uniquely recover the differential message.
	The dashed line represents the adversary's separate observation of the first output channel.}
	\label{fig:pmu-relay}
\end{figure}

\subsection{Application of anti-Latin hypercubes in constructing entangled quantum states}

Orthogonal arrays and multipartite quantum entangled states are closely connected.
Goyeneche and \.Zyczkowski~\cite{GZ2014} established a correspondence between non-redundant orthogonal arrays and $k$-uniform quantum states.
In that construction, orthogonality of the array guarantees uniform distribution of the diagonal entries of the corresponding reduced states, while non-redundancy forces the off-diagonal entries to vanish.
Because anti-Latin hypercubes are closely related to orthogonal arrays, we discuss the construction of $k$-uniform quantum states from anti-Latin hypercubes.

Let $Q$ be a set with $d$ elements.
For a three-dimensional anti-Latin hypercube $f:Q^3\to Q$, we say that $f$ is face-balanced if, after fixing any one coordinate, every element occurs exactly $d$ times in the resulting two-dimensional section.
We illustrate below how the face-balanced property together with phase cancellation can be used to construct 2-uniform quantum states.

\begin{example}
	Let $q\ge 2$ be an integer and set $Q=\mathbb Z_q^2$.
	Write $x=(a,u)$, $y=(b,v)$, and $z=(c,w)$.
	Define $f_i:Q^3\to Q$, $1\le i\le 3$, by
	\[
	\begin{aligned}
	f_1(x,y,z)&=(a+c,b+c),\\
	f_2(x,y,z)&=(u+w,v+w),\\
	f_3(x,y,z)&=(a+c+w,v+c+w),
	\end{aligned}
	\]
	where all arithmetic is performed in $\mathbb Z_q$.

	Each function takes the form $(A+C,B+C)$, where $(A,B,C)$ are respectively $(a,b,c)$, $(u,v,w)$, and $(a,v,c+w)$.
	Within each function, $A$, $B$, and $C$ are determined by $x$, $y$, and $z$, respectively, through $q$-to-one maps from $Q$ to $\mathbb Z_q$.
	Consequently, varying along any coordinate line yields exactly $q$ distinct outputs, each occurring $q$ times.
	Fixing one input determines one of $A,B,C$. The prescribed output then determines the other two.
	Each of those two quantities has $q$ preimages, so every output appears exactly $q^2$ times in the section.
	Hence $f_1,f_2,f_3$ are face-balanced three-dimensional anti-Latin hypercubes of order $q^2$.

	Further, write $f_i(x,y,z)=(r_i,s_i)$ for $1\le i\le 3$.
	From the definitions,
	\[
	\begin{aligned}
	w&=r_3-r_1, & c&=s_3-s_2,\\
	a&=r_1-c,   & b&=s_1-c,\\
	u&=r_2-w,   & v&=s_2-w.
	\end{aligned}
	\]
	Therefore the map
	{\small\[
	F:Q^3\to Q^3,\quad
	(x,y,z)\mapsto(f_1(x,y,z),f_2(x,y,z),f_3(x,y,z))
	\]}
	is bijective, which means that $f_1,f_2,f_3$ are three mutually $3$-orthogonal three-dimensional anti-Latin hypercubes.

	We now construct multipartite uniform quantum states using first a single anti-Latin hypercube and then the three mutually orthogonal ones.
	Let $\omega=\exp(2\pi\mathrm{i}/q)$.
	For an $n$-partite pure quantum state $|\Psi\rangle$, let $\rho=|\Psi\rangle\langle\Psi|$ denote its density matrix, and write
	\[
	\rho_{ij}
	=\operatorname{Tr}_{\{1,\dots,n\}\setminus\{i,j\}}(\rho)
	\]
	for the bipartite reduced density matrix of the $i$-th and $j$-th subsystems, where $\operatorname{Tr}$ denotes the partial trace over the remaining subsystems.
	More generally, $\rho_S=\operatorname{Tr}_{[n]\setminus S}(|\Psi\rangle\langle\Psi|)$, where the subscript labels the retained subsystems.
	$I_m$ stands for the $m\times m$ identity matrix, and $|x,y,\dots\rangle$ denotes the tensor product of orthonormal computational basis states labelled by elements of the alphabet.

	Each subsystem has local dimension $q^2$.
	If
	\[
	\rho_{ij}=\frac{I_{q^4}}{q^4},
	\qquad 1\le i<j\le n,
	\]
	then $|\Psi\rangle$ is called an $n$-partite 2-uniform quantum state.

	\medskip
	\noindent
	\textbf{(1) Construction of a four-partite 2-uniform quantum state from one anti-Latin hypercube.}

	Consider $f_1$ and define the four-partite state
	\begin{equation*}
|\Psi_1\rangle
={} \frac{1}{q^3}
\sum_{a,b,c,u,v,w\in\mathbb Z_q}
\omega^{av+bw+cu+uv+vw+wu}  
 \cdot|x,y,z,f_1(x,y,z)\rangle.  
\end{equation*}
	By the face-balanced property of $f_1$, every diagonal entry of $\rho_{14}$, $\rho_{24}$, and $\rho_{34}$ equals $1/q^4$.

	We now examine the off-diagonal entries of the corresponding reduced density matrices.
	For $\rho_{14}$, let the difference in the first subsystem be $(\Delta a,\Delta u)$.
	If an off-diagonal entry receives a contribution when $(\Delta a,\Delta u)\ne(0,0)$, the summation contains the character sum
	$ 
	\sum_{v,w\in\mathbb Z_q}
	\omega^{(\Delta a+\Delta u)v+\Delta u w}. 
	$  
	Since $\Delta a+\Delta u$ and $\Delta u$ cannot both vanish, orthogonality of characters implies that this sum is zero.
	Off-diagonal contributions also vanish when the labels of the first subsystem coincide while those of the fourth differ.
	Consequently, $	\rho_{14}=\frac{I_{q^4}}{q^4}.	$ 

	Similarly, for $\rho_{24}$ and $\rho_{34}$, the off-diagonal summations contain
	\[
	\sum_{u,w\in\mathbb Z_q}
	\omega^{\Delta v u+(\Delta b+\Delta v)w}
	\]
	and
	\[
	\sum_{u,v\in\mathbb Z_q}
	\omega^{(\Delta c+\Delta w)u+\Delta w v},
	\]
	respectively.
	These sums vanish whenever the corresponding input labels differ.
	Concretely, after fixing the row and column indices of the reduced density matrix, for contributions to $\rho_{14}$ the values of $b,c$ are fixed while $v,w$ vary freely; for $\rho_{24}$, $a,c$ are fixed while $u,w$ vary freely; for $\rho_{34}$, $a,b$ are fixed while $u,v$ vary freely.
	When the two input labels differ, at least one coefficient in the exponent is nonzero in $\mathbb Z_q$.
	The identity $\sum_{h\in\mathbb Z_q}\omega^{kh}=0$ for $k\ne 0$ guarantees this cancellation for every integer $q\ge 2$.

	Hence
	$ 
	\rho_{14}=\rho_{24}=\rho_{34}
	=\frac{I_{q^4}}{q^4}.
	$ 
	Since $|\Psi_1\rangle$ is pure, Schmidt decomposition implies that any pair of complementary subsystems have reduced density matrices with the same non-zero eigenvalues.
	Therefore
	$ 
	\rho_{12}=\rho_{13}=\rho_{23}
	=\frac{I_{q^4}}{q^4},
	$ 
	so $|\Psi_1\rangle$ is a four-partite 2-uniform quantum state.

	\medskip
	\noindent
	\textbf{(2) Construction of a six-partite 2-uniform quantum state from three mutually orthogonal anti-Latin hypercubes.}

	Using $f_1,f_2,f_3$, define the six-partite state
	\begin{equation*}
|\Psi_2\rangle
={} \frac{1}{q^3}
\sum_{a,b,c,u,v,w\in\mathbb Z_q}
\omega^{av+bw+cu}  
 \cdot|x,y,z,f_1(x,y,z),f_2(x,y,z),f_3(x,y,z)\rangle. 
\end{equation*}

	By the face-balanced property and mutual orthogonality of $f_1,f_2,f_3$, every diagonal entry of every bipartite reduced density matrix equals $1/q^4$.

	For reduced density matrices formed by two input subsystems, injectivity of $F$ ensures that all off-diagonal entries are zero.
	For reduced density matrices formed by two output subsystems, tracing over all input subsystems also yields vanishing off-diagonal entries.

	We now consider reduced density matrices formed by one input subsystem and one output subsystem.
	The partial trace requires agreement of the two summands on the remaining two input subsystems and the remaining two output subsystems.
	Write $\Delta x=x-x'$, and define $\Delta y,\Delta z$ and componentwise differences similarly.
	From the expressions for the three output functions, setting the differences of the traced outputs to zero yields the constraints in the table below.
	\[
	\begin{array}{c|ccc}
	\text{retained input subsystem} & 4\ (f_1) & 5\ (f_2) & 6\ (f_3)\\ \hline
	1\ (x) & \Delta x=0 & \Delta a=0 & \Delta x=0\\
	2\ (y) & \Delta v=0 & \Delta y=0 & \Delta y=0\\
	3\ (z) & \Delta z=0 & \Delta z=0 & \Delta z=0
	\end{array}
	\]
	The three columns correspond to the retained output subsystem.
	For example, retaining subsystems $1$ and $5$ forces $y=y'$ and $z=z'$, so $f_1=f_1'$ and $f_3=f_3'$ only require $a=a'$, with no restriction on $u-u'$.
	Here $f_j'=f_j(x',y',z')$.
	All seven pairings other than $\rho_{15}$ and $\rho_{24}$ force all inputs to coincide, so they produce no off-diagonal contributions.
	For $\rho_{15}$, the retained indices fix $a,u,u',w,v$, while $c$ remains free.
	For $\rho_{24}$, the retained indices fix $b,b',v,a,c$, while $w$ remains free.

	For $\rho_{15}$, possible off-diagonal contributions correspond to $a=a'$ and $u\ne u'$.
	The resulting phase difference is $c(u-u')$.
	Since $c$ runs freely over $\mathbb Z_q$ and
	$
	\sum_{c\in\mathbb Z_q}\omega^{c(u-u')}=0,
	$ 
	all off-diagonal entries of $\rho_{15}$ vanish.

	Similarly, for $\rho_{24}$, possible off-diagonal contributions correspond to $v=v'$ and $b\ne b'$.
	Because
	$
	\sum_{w\in\mathbb Z_q}\omega^{(b-b')w}=0,
	$ 
	all off-diagonal entries of $\rho_{24}$ also vanish.

	In summary, for every $1\le i<j\le 6$,
	$
	\rho_{ij}=\frac{I_{q^4}}{q^4}.
	 $ 
	Hence $|\Psi_2\rangle$ is a six-partite 2-uniform quantum state.

	Moreover, the $3$-orthogonality of $f_1,f_2,f_3$ implies that the reduced density matrix of the three output subsystems satisfies
	$ 
	\rho_{456}=\frac{I_{q^6}}{q^6}.
	$ 
The six-partite state is thus established to be 2-uniform, with the additional property that the particular three-output marginal is maximally mixed.
	This further illustrates the role of orthogonality among anti-Latin hypercubes in constructing multipartite reduced states.
\end{example}

\begin{remark}
	The two constructions above differ substantially from traditional constructions based on non-redundant orthogonal arrays.
	Let $d_{\min}(A)$ denote the minimum number of coordinates at which two distinct rows of the array $A$ differ.
	An orthogonal array of strength $r$ is called non-redundant if deleting any $r$ columns leaves the rows pairwise distinct; equivalently, $d_{\min}(A)\ge r+1$.
	Define
	\[
	A_1=\{(x,y,z,f_1(x,y,z)):x,y,z\in Q\}
	\]
	and
\[ 
 A_2=\{ (x,y,z,f_1(x,y,z),  
         f_2(x,y,z),f_3(x,y,z)):~
        x,y,z\in Q\}. 
\]
	Taking the elements of $A_1$ and $A_2$ as rows, the face-balanced property and mutual orthogonality of the anti-Latin hypercubes imply that $A_1$ and $A_2$ are 
$	\mathrm{OA}(q^6,4,q^2,2)$ 
	 and $
	\mathrm{OA}(q^6,6,q^2,2),
	$ 
	respectively.

	For $A_1$, changing only $u$ while keeping the other variables fixed produces two rows that differ only in the first column.
	Thus $
	d_{\min}(A_1)=1.$

	For $A_2$, since $f_1,f_2,f_3$ are mutually $3$-orthogonal anti-Latin hypercubes, distinct input triples yield distinct output triples.
	Any two distinct rows therefore differ in at least one input column and one output column, so 
	$
	d_{\min}(A_2)\ge 2.$ 
	On the other hand, changing only $u$ while keeping the other variables fixed yields two rows differing only in the first and fifth columns, giving $ 
	d_{\min}(A_2)=2.$

	An orthogonal array of strength $2$ satisfies the non-redundancy condition if and only if its minimum Hamming distance is at least $3$.
	Consequently, neither $A_1$ nor $A_2$ is non-redundant, and the construction of 2-uniform states from non-redundant arrays in~\cite{GZ2014} cannot be applied directly.
	In fact, if all phase factors in these two quantum states were replaced by $1$, the resulting states would not be 2-uniform.

	Unlike the traditional approach, our construction uses the face-balanced property and mutual orthogonality of anti-Latin hypercubes to ensure uniform diagonal entries of the bipartite reduced density matrices, and uses character orthogonality to cancel the off-diagonal terms arising from the repeated structure.
	Thus 2-uniform quantum states can be obtained even when the minimum Hamming distance of the corresponding orthogonal array is only $1$ or $2$.

	These results show that the special repeated structure of anti-Latin hypercubes does not obstruct the construction of multipartite uniform quantum states.
	In addition, orthogonality among several anti-Latin hypercubes not only increases the number of quantum subsystems but also raises the minimum Hamming distance of the associated orthogonal array, reducing the number of off-diagonal terms that must be cancelled by phase interference.
\end{remark}

\subsection{Further research problems}

Based on the results of this paper, the following directions merit further investigation.

\begin{enumerate}
	\item \textbf{Maximum number of mutually orthogonal anti-Latin hypercubes.}
	We prove that $M_3(10)=T_3(10)$, with the common value lying between $4$ and $9$.
	If $\OA(1000,5,10,3)$ does not exist, then $M_3(10)=4$.
	If such an array exists, then $M_3(10)\ge 5$, and cases with $6$ to $9$ columns still need to be examined to determine the maximum.

	For general $t\ge 4$, one may study conditions under which $M_t(d)=T_t(d)$ holds, improve the sufficient thresholds given in this paper, and investigate constructions of mutually orthogonal anti-Latin hypercubes for small orders.

	\item \textbf{Multiplicity of symbols on coordinate lines.}
An open problem is to determine quantitative bounds on the multiplicities of repeated symbols along coordinate lines and to identify extremal constructions for prime-power and non-prime-power orders.
	Moreover, one may ask whether it is possible to increase the symbol multiplicity on coordinate lines while preserving mutual orthogonality.

	\item \textbf{More general network observation models.}
	This paper develops the repetition condition for a single observed output channel and derives a guessing-probability bound for passive observation of all but one input coordinate.
	Extensions include the scenario where the adversary observes multiple output channels or uses more general strategies for active tampering across multiple inputs or transmissions.
	Quantities such as the optimal guessing probability and conditional mutual information can be used to characterize information leakage, and the minimal number of output channels required under different security requirements can be analyzed.

	\item \textbf{Applications of anti-Latin hypercubes in quantum information.}
	Previous work has established connections between orthogonal Latin squares and orthogonal arrays, mutually unbiased bases, multipartite uniform quantum states, and quantum error-correcting codes~\cite{GZ2014,WB2005}.
	Using the face-balanced property and mutual orthogonality of anti-Latin hypercubes together with suitable phase functions, we construct 2-uniform quantum states from support arrays 
that fail the non-redundancy condition.
	Future work may explore the section-balanced properties and special repeated structures of higher-dimensional anti-Latin hypercubes, study their applications in constructing multipartite quantum states with higher uniformity strength, mutually unbiased bases, and quantum error-correcting codes, and relate the maximum number of mutually orthogonal anti-Latin hypercubes to the parameters of these quantum structures.
\end{enumerate}

\vskip 12pt

\section*{Declaration of Generative AI Use}
During the preparation of this manuscript, the authors used generative
AI to assist in checking calculations and revising the language and
exposition. The authors reviewed and edited the AI-assisted material
and take full responsibility for the content of the manuscript.


\begin{thebibliography}{99}

\bibitem{hayashi}
M. Hayashi and N. Cai,
``Secure non-linear network code over a one-hop relay network,''
\emph{IEEE J. Sel. Areas Inf. Theory}, vol. 2, no. 1, pp. 296--305, 2021.


\bibitem{CaiYeung2002}
N. Cai and R. W. Yeung, ``Secure network coding,''
in \emph{Proc. IEEE Int. Symp. Inf. Theory}, pp. 323, 2002.

\bibitem{CaiYeung2011}
N. Cai and R. W. Yeung, ``Secure network coding on a wiretap network,''
\emph{IEEE Trans. Inf. Theory}, vol. 57, no. 1, pp. 424--435, 2011.	


\bibitem{aoyama}
E. Aoyama, S. Hasegawa, M. Hayashi, and T. Sagara,
 ``Mutually orthogonal anti-Latin squares,''
arXiv:2608.30082v1, 2026. [Online].

\bibitem{bush}
K. A. Bush,
 ``Orthogonal arrays of index unity,''
\emph{Ann. Math. Statist.}, vol. 23, pp. 426--434, 1952.

\bibitem{stinson}
D. R. Stinson,
 ``A short proof of the nonexistence of a pair of orthogonal Latin squares of order six,''
 \emph{J. Combin. Theory Ser. A}, vol. 36, pp. 373--376, 1984.

\bibitem{Xhafa2025AoA}
A. Xhafa, F. Fabra, D. Egea-Roca, J. A. L\'opez-Salcedo, and G. Seco-Granados,
``Experimental investigation of AoA estimation and antenna calibration with 5G NR signals using USRP devices,''
\emph{IEEE Trans. Instrum. Meas.}, vol. 74, Art. no. 5504515, 2025.

\bibitem{SheremetFokin2026AoA}
N. Sheremet and G. Fokin, ``Experimental validation of an SDR-based direction of arrival estimation testbed,''
\emph{Information}, vol. 17, no. 4, Art. no. 313, 2026.


\bibitem{tenmols}
C. Bright, A. Keita, and B. Stevens,``Orthogonal Latin squares of order ten with two relations: A SAT investigation,'' \emph{Discrete Math. Algorithms Appl.},
vol.18, no.10, Art. no. 2550156, 2025.

\bibitem{singleton}
R. C. Singleton,
``Maximum distance $q$-nary codes,''
\emph{IEEE Trans. Inf. Theory}, vol. 10, no. 2, pp. 116--118, Apr. 1964.


\bibitem{DOE2016synchrophasor}
U.S. Department of Energy.
\emph{Synchrophasor Technology Advancement in ARRA Projects}.
Final report, March 2016, Fig.~2.2.

\bibitem{NASPI2016phaseangle}
North American Synchrophasor Initiative.
\emph{Using Synchrophasor Data for Phase Angle Monitoring}.
Technical report NASPI-2016-TR-003, May 2016.


\bibitem{GZ2014}
D. Goyeneche and K. \.Zyczkowski, ``Genuinely multipartite entangled states and orthogonal arrays,''
\emph{Phys. Rev. A}, vol. 90, Art. no. 022316, 2014.

\bibitem{WB2005}
P. Wocjan and T. Beth, ``New construction of mutually unbiased bases in square dimensions,''
\emph{Quantum Inf. Comput.}, vol. 5, pp. 93--101, 2005.

\end{thebibliography}
\end{document}